\documentclass[%
11pt,
 a4paper,
 reprint,
 amsmath,amssymb,
 aps
]{article}
\pdfoutput=1

\usepackage{jheppubmod}
\usepackage[utf8]{inputenc}
\usepackage{amsmath,amsfonts,amstext,amssymb,mathrsfs,mathtools}
\usepackage{graphicx}
\usepackage{tikz}
\usetikzlibrary{decorations.markings}
\usepackage{comment}
\usepackage{dutchcal}
\usepackage{feynmp-auto}
\usepackage{color}
\usepackage[sorting=none]{biblatex}
\bibliography{references}
\usepackage{appendix}

\newcommand{\secref}[1]{Section \ref{#1}}

\newcommand{\figref}[1]{Fig. \ref{#1}}

\begin{document}

\title{Classical proof of the black hole soft photon theorem}
\author{Nava Gaddam}
\emailAdd{n.k.gaddam@uu.nl}
\affiliation{Institute for Theoretical Physics and Center for Extreme Matter and Emergent Phenomena, Utrecht University, 3508 TD Utrecht, The Netherlands.}
\date{\today}

\abstract{A soft theorem states that the radiation emitted at low frequency in a scattering process is fixed by the particles that enter and leave it. A soft photon theorem of this kind was recently derived near the horizon of a Schwarzschild black hole, from scattering amplitudes. In this paper, we give a classical proof of this theorem using Maxwell's equations in the Schwarzschild background. The radiation of a process near the horizon is fixed by the charges of the incoming and outgoing particles, by their angles, and by whether each moves towards the horizon or away from it. Nothing else about the process enters. The radiation is emitted equally towards the horizon and away from it, and the classical result agrees with the amplitude. The part that moves away from the horizon is reflected by the potential of the black hole and returns. The theorem therefore holds in a window of frequencies, whose lower end tends to zero as the process approaches the horizon. Within this window the corrections contain no logarithm of the frequency, in contrast to four-dimensional flat space. The Ward identity of the soft charge follows from the field equations as well.}

\maketitle

\section{Introduction}\label{sec:clIntro}

A soft theorem is usually stated for scattering amplitudes \cite{Weinberg:1965nx}, but it has a classical counterpart. In flat space the radiation emitted at low frequency by a set of classical objects that come in, scatter and go out is fixed by their asymptotic momenta. This classical soft theorem was first obtained as a limit of the quantum one and then proved from the classical equations of motion, including the logarithmic terms that appear at subleading order in four dimensions \cite{Laddha:2018rle, Sahoo:2018lxl, Laddha:2019yaj, Saha:2019tub, Sahoo:2020ryf, Sahoo:2021ctw}. The proof makes no assumption about the scattering process. It needs only that the interaction is confined to a finite region, outside which the objects move under their long-range fields. For gravitational radiation the classical zero-frequency limit goes back to \cite{Smarr:1977fy}. Classical soft factors have also been extracted from the radiation of a probe that is scattered by a black hole \cite{Fernandes:2020tsq, Banerjee:2020dww, Banerjee:2021llh}.

In \cite{Feleppa:2026inb} a soft photon theorem was derived near the horizon of a Schwarzschild black hole, for scalar QED, together with the Ward identity and the memory that complete the black hole infrared triangle. Soft photon hair on the horizon was described in \cite{Hawking:2016msc, Choi:2018oel}. The derivation of the soft theorem in \cite{Feleppa:2026inb} used the Feynman rules of the near-horizon theory, building on the framework developed in \cite{Betzios:2016yaq, Gaddam:2020rxb, Gaddam:2020mwe, Feleppa:2023eoi}. On the legs that are collinear with the photon it is controlled only where the transverse mass of the photon may be held fixed, and elsewhere the soft factor was fixed by a leading-order computation with the field equations. In this paper we derive the theorem from the classical Maxwell equations, for legs on either radial branch. The photon is never put on a mass shell, so the derivation applies whether the frequency is large or small compared with $1/R$.

In each partial wave the radial electric flux through a sphere obeys the wave equation of the free radiative mode, sourced by the two-dimensional curl of the current. The radiation of a charge that falls into a Schwarzschild black hole has long been computed in partial waves \cite{Ruffini:1972pw, Cardoso:2003cn, Folacci:2018vtf, Brito:2024tqd}. A charge moving on a null ray does not source the flux. The total source of a scattering process is then the circulation of the current around the boundary of the region in which the process takes place. It is the change in the sum of the charges of the legs, each weighted by the sign of its radial velocity and by the spherical harmonic at its angle. Nothing about the interior of the region enters. Near the horizon every leg becomes radial and null, so these are the only asymptotic data a leg has.

We then construct the retarded Green function of the near-horizon wave operator exactly. Before the radiation has been reflected by the potential it is the massless Green function in two dimensions, which is constant inside the light cone. The radiated field is therefore a step of the same height on the outgoing and the ingoing branch, and it carries no power of the frequency. Expanded in oscillators, it is exactly the soft theorem found in \cite{Feleppa:2026inb}.

The same Green function shows what happens later. The outgoing step is reflected by the potential with a change of sign, and it returns after a Killing time of about twice the tortoise distance from the process to the radius at which the potential becomes of order $1/R^2$. Once it has returned, the radial electric flux through a surface near the horizon is back at its initial value. A charged leg that moves outward slows down and turns back as well, unless it has enough energy to escape. If it turns where the potential of the photon is negligible, it radiates exactly as if it had reversed its direction at the point where its two null asymptotes meet. For a process at a given position the soft theorem with both branches therefore holds in a window of frequencies, bounded below by the inverse of the earliest return time and above by the energy of the hard process. The lower end tends to zero as the process is taken to the horizon. Inside the window the corrections come from the size of the process and from the legs, which are not exactly null. We show that a leg with a mass changes the field only until the leg itself has passed, and that it passes after a finite delay, also under the forces of the other charges. The corrections therefore contain no logarithm of the frequency, in contrast to four-dimensional flat space. In the difference between the out- and in-fields, the memory carried by the radiation cancels the change in the Coulomb memory of the charges. This is the Ward identity of \cite{Feleppa:2026inb}.

We work with Maxwell's equations on a Schwarzschild background with test charges, in the even-parity sector. The backreaction on the geometry is not included. The legs move on geodesics, and we consider the forces between the charges towards the end of the paper. A leg with enough energy to escape to infinity is followed only as far as the near-horizon region extends.

The paper is organised as follows. \secref{sec:clSetup} writes the Maxwell equations with sources in partial waves and derives the wave equation for the radial electric flux. \secref{sec:clPointCharges} evaluates its source for point charges and for a general scattering process. \secref{sec:clGreen} constructs the retarded Green function, and \secref{sec:clRadiated} obtains the radiated field and the soft theorem and compares it with the amplitude. \secref{sec:clLateTimes} treats the reflection by the potential and the legs that turn back. \secref{sec:clCorrections} collects the corrections, and \secref{sec:clGaussLaw} gives the memory. We conclude in \secref{sec:clConclusions}.

\section{The Maxwell field with sources}\label{sec:clSetup}

In this section we write the Maxwell equations with sources in partial waves. From them we derive a first-order equation for the Gauss function, \eqref{eqn:clGauss}, and a wave equation for the radial electric flux, \eqref{eqn:clCurl}. We follow the conventions of \cite{Feleppa:2026inb} and summarise necessary details here. The exterior of a Schwarzschild black hole of radius $R$ has the metric
\begin{equation}\label{eqn:metric}
    \mathrm{d}s^2 ~ = ~ f\left(r\right)\left( - \mathrm{d}t^2 + \mathrm{d}r^{*2}\right) + r^2 \mathrm{d}\Omega^2 \, , \qquad f\left(r\right) ~ = ~ 1 - \dfrac{R}{r} \, , \qquad \dfrac{\mathrm{d}r^*}{\mathrm{d}r} ~ = ~ \dfrac{1}{f\left(r\right)} \, .
\end{equation}
Lowercase indices $a, b$ run over $\left(t, r^*\right)$ and are raised and lowered with the flat metric $\eta_{ab} = \mathrm{diag}\left(-1, 1\right)$, while uppercase indices run over the sphere. We write $\epsilon_{ab}$ for the Levi-Civita tensor of $\eta_{ab}$, with $\epsilon_{t r^*} = +1$, and
\begin{equation}\label{eqn:epsilonIdentities}
    {\epsilon_a}^{b} ~ \coloneqq ~ \eta^{bc}\epsilon_{ac} \, , \qquad \epsilon^{ba}{\epsilon_a}^{d} ~ = ~ \eta^{bd} \, , \qquad \Box_\eta ~ \coloneqq ~ \eta^{ab}\partial_a\partial_b ~ = ~ - \partial^2_t + \partial^2_{r^*} \, .
\end{equation}
The null coordinates are $u = t - r^*$ and $v = t + r^*$. A wave that moves along a ray of constant $u$ is outgoing, and one that moves along a ray of constant $v$ is ingoing. We label the two radial directions by $\sigma = +1$ and $\sigma = -1$, for waves and for charges alike. The horizon is at $r^* \rightarrow - \infty$. Near it $r \simeq R$ and, with the additive constant in $r^*$ chosen suitably, $f\left(r\right) \simeq e^{r^*/R}$.

The Maxwell equations are $J_\nu = g_{\nu\rho}\nabla_\mu F^{\mu\rho}$. We expand the field and the current in real spherical harmonics, $A_a = \sum_{\ell m} A^{\ell m}_a Y_{\ell m}$ and $J_a = \sum_{\ell m} J^{\ell m}_a Y_{\ell m}$. The even-parity part of the transverse components is $A_A = \sum_{\ell m} A^{+}_{\ell m}\partial_A Y_{\ell m}$, and $J^{+}_{\ell m}$ is the corresponding component of $J_A$. The odd-parity sector decouples and we do not consider it in this article. The transverse Maxwell equation of the even sector is solved by
\begin{equation}\label{eqn:chiaSoln}
    A^{\ell m}_a ~ = ~ \partial_a A^{+}_{\ell m} + \chi^{\ell m}_a \, , \qquad \chi^{\ell m}_a ~ = ~ \epsilon_{ab}\partial^b\Psi_{\ell m} + \partial_a\rho_{\ell m} \, , \qquad \Box_\eta\rho_{\ell m} ~ = ~ - f\left(r\right) J^{+}_{\ell m} \, .
\end{equation}
This defines the Moncrief variable $\Psi_{\ell m}$ \cite{Moncrief:1974am, Ruffini:1972pw} for $\ell > 0$. For $\ell = 0$ there is no radiative degree of freedom, and the radial electric flux is fixed by Gauss' law. The Moncrief variable is invariant under gauge transformations, which shift $A^{\ell m}_a$ and $\partial_a A^{+}_{\ell m}$ alike, and the scalar $\rho_{\ell m}$ is fixed by the transverse current. From \eqref{eqn:chiaSoln},
\begin{equation}\label{eqn:PsiIdentities}
    \eta^{ab}\partial_a\chi^{\ell m}_b ~ = ~ \Box_\eta\rho_{\ell m} \, , \qquad \epsilon^{ab}\partial_a\chi^{\ell m}_b ~ = ~ \Box_\eta\Psi_{\ell m} \, , \qquad \partial_a\chi^{\ell m}_b - \partial_b\chi^{\ell m}_a ~ = ~ - \epsilon_{ab}\,\Box_\eta\Psi_{\ell m} \, ,
\end{equation}
and the longitudinal Maxwell equation reads
\begin{equation}\label{eqn:eomJa}
    J^{\ell m}_a ~ = ~ \dfrac{1}{r^2}\,\partial_d\left[\dfrac{r^2}{f\left(r\right)}\,\eta^{de}\left(\partial_e\chi^{\ell m}_a - \partial_a\chi^{\ell m}_e\right)\right] - \dfrac{\ell\left(\ell+1\right)}{r^2}\,\chi^{\ell m}_a \, .
\end{equation}
No near-horizon approximation has been made in these equations. In what follows, we use two variables,
\begin{equation}\label{eqn:clVariables}
    \mathcal{E}_{\ell m} ~ = ~ \dfrac{r^2}{f\left(r\right)} \, \Box_\eta \Psi_{\ell m}
    \qquad \text{and} \qquad
    G_{\ell m} ~ = ~ \mathcal{E}_{\ell m} - \ell\left(\ell+1\right)\Psi_{\ell m} \, ,
\end{equation}
the radial electric flux through a sphere and the Gauss function. By the third identity of \eqref{eqn:PsiIdentities} the first variable is $\mathcal{E}_{\ell m} = - r^2 F^{\ell m}_{t r^*}/f\left(r\right)$, the partial-wave component of the radial electric field multiplied by $r^2$. By the same identity, and using $\eta^{de}\epsilon_{ea} = - {\epsilon_a}^{d}$, we write \eqref{eqn:eomJa} as
\begin{equation}\label{eqn:clMaxwellA}
    r^2 J^{\ell m}_a ~ = ~ {\epsilon_a}^{d} \, \partial_d \mathcal{E}_{\ell m} - \ell\left(\ell+1\right) \chi^{\ell m}_a \, .
\end{equation}
Contracting \eqref{eqn:clMaxwellA} with $\epsilon^{ba}$, and using $\epsilon^{ba}{\epsilon_a}^{d} = \eta^{bd}$ together with \eqref{eqn:chiaSoln}, gives
\begin{equation}\label{eqn:clGauss}
    \partial_a G_{\ell m} ~ = ~ {\epsilon_a}^{b}\left( r^2 J^{\ell m}_b + \ell\left(\ell+1\right)\partial_b \rho_{\ell m}\right) \, .
\end{equation}
Acting instead on \eqref{eqn:clMaxwellA} with $\epsilon^{ba}\partial_b$, the first term on the right becomes $\eta^{bd}\partial_b\partial_d\mathcal{E}_{\ell m}$, and the second becomes $-\ell\left(\ell+1\right)\Box_\eta\Psi_{\ell m}$ by the second identity of \eqref{eqn:PsiIdentities}. Using the definition of the radial electric flux \eqref{eqn:clVariables}, this is
\begin{equation}\label{eqn:clCurl}
    \left(\Box_\eta - \mu^2_\ell\right)\mathcal{E}_{\ell m} ~ = ~ \epsilon^{ab}\partial_a\left(r^2 J^{\ell m}_b\right) \, , \quad \text{where} \quad \mu^2_\ell ~ = ~ \dfrac{f\left(r\right)\ell\left(\ell+1\right)}{r^2} \, .
\end{equation}
The radial electric flux obeys the same wave equation as the free Moncrief variable, and its source is the two-dimensional curl of the current $r^2 J^{\ell m}_a$. The scalar $\rho_{\ell m}$ has dropped out, since $\epsilon^{ab}\partial_a\partial_b\rho_{\ell m} = 0$. The curl of the current is also what the radiative mode couples to in the cubic vertex of \cite{Feleppa:2026inb}.

The Moncrief variable itself can be recovered from \eqref{eqn:clVariables},
\begin{equation}\label{eqn:clPsiFromEG}
    \ell\left(\ell+1\right)\Psi_{\ell m} ~ = ~ \mathcal{E}_{\ell m} - G_{\ell m} \, ,
    \qquad \text{and} \qquad
    \left(\Box_\eta - \mu^2_\ell\right)\Psi_{\ell m} ~ = ~ \dfrac{f\left(r\right)}{r^2} \, G_{\ell m} \, .
\end{equation}
The second relation is the definition of $\mathcal{E}_{\ell m}$ rewritten. The first splits $\Psi_{\ell m}$ into a part that propagates from the sources according to \eqref{eqn:clCurl} and a part fixed locally by the charges through \eqref{eqn:clGauss}.

\section{Point charges}\label{sec:clPointCharges}

The field equations \eqref{eqn:clGauss} and \eqref{eqn:clCurl} hold for any current. In this section we evaluate their right-hand sides for point charges. We first write the current of a single charge in partial waves and find its Gauss function. We then describe how a charge moves near the horizon, and compute the source of the radial electric flux for one charge and for a scattering process.

\subsection{The current of a point charge}\label{sec:clCurrent}

A point charge on the worldline $X^\mu\left(\tau\right)$ has the current
\begin{equation}\label{eqn:clPointCurrent}
    J^\mu\left(x\right) ~ = ~ e \int \mathrm{d}\tau \, U^\mu \, \dfrac{\delta^4\left(x - X\left(\tau\right)\right)}{\sqrt{-g}} \, , \qquad U^\mu ~ \coloneqq ~ \dfrac{\mathrm{d}X^\mu}{\mathrm{d}\tau} \, ,
\end{equation}
where $\tau$ is the proper time and $U^\mu$ the four-velocity. The constant $e$ is the charge as it enters the Maxwell equations $J_\nu = g_{\nu\rho}\nabla_\mu F^{\mu\rho}$ of \secref{sec:clSetup}. Its relation to the charge $q$ of the scalar field of \cite{Feleppa:2026inb} is fixed at the end of this subsection.

We consider a charge, labelled by $n$, that moves radially at the fixed angle $\Omega_n$. Its worldline is $X^\mu\left(\tau\right) = \left(T\left(\tau\right), X_n\left(\tau\right), \Omega_n\right)$ in the coordinates $\left(t, r^*, \Omega\right)$. Angular motion is of higher order near the horizon, as we show in \secref{sec:clKinematics}, and we return to it in \secref{sec:clCorrections}. We now write  \eqref{eqn:clPointCurrent} in its partial-wave components in the following way.

First, in these coordinates the metric \eqref{eqn:metric} has $\sqrt{-g} = f\left(r\right) r^2\sqrt{\gamma}$, with $\gamma$ the determinant of the metric on the unit sphere. Lowering the index with $g_{ab} = f\left(r\right)\eta_{ab}$ cancels the factor of $f\left(r\right)$,
\begin{equation}
    r^2 J_a ~ = ~ e_n \, \eta_{ab} \int \mathrm{d}\tau \, U^b \, \delta\left(t - T\left(\tau\right)\right)\delta\left(r^* - X_n\left(\tau\right)\right) \dfrac{\delta^2\left(\Omega - \Omega_n\right)}{\sqrt{\gamma}} \, .
\end{equation}
Second, we project onto the spherical harmonics, $J^{\ell m}_a = \int \mathrm{d}^2\Omega \, \sqrt{\gamma} \, Y_{\ell m} J_a$. The delta function on the sphere replaces $Y_{\ell m}$ by its value at the angle of the charge, so that
\begin{align}\label{eqn:clReducedCurrent}
    &r^2 J^{\ell m}_a ~ = ~ \kappa_n \, \eta_{ab} \, j^b_n \, , \qquad \text{where we defined} \\
    &\kappa_n ~ \coloneqq ~ e_n Y_{\ell m}\left(\Omega_n\right) \, , \qquad \text{and} \qquad j^b_n ~ \coloneqq ~ \int \mathrm{d}\tau \, U^b \, \delta\left(t - T\left(\tau\right)\right)\delta\left(r^* - X_n\left(\tau\right)\right) \, . \nonumber
\end{align}
We call $r^2 J^{\ell m}_a$ the reduced current. It is the current of a charge $\kappa_n$ in the two-dimensional $\left(t, r^*\right)$ plane. Third, we carry out the integral over $\tau$ with the first delta function, using $\mathrm{d}\tau = \mathrm{d}T/U^t$. This parametrises the worldline by the time $t$, and with $\dot{X}_n \coloneqq \mathrm{d}X_n/\mathrm{d}t = U^{r^*}/U^t$ it gives
\begin{equation}\label{eqn:clCurrentComponents}
    j^t_n ~ = ~ \delta\left(r^* - X_n\left(t\right)\right) \, , \qquad j^{r^*}_n ~ = ~ \dot{X}_n \, \delta\left(r^* - X_n\left(t\right)\right) \, .
\end{equation}
Since $\eta_{tt} = -1$ and $\eta_{r^* r^*} = 1$, the two components of the reduced current are
\begin{equation}\label{eqn:clReducedComponents}
    r^2 J^{\ell m}_t ~ = ~ - \, \kappa_n \, \delta\left(r^* - X_n\left(t\right)\right) \quad \text{and} \quad r^2 J^{\ell m}_{r^*} ~ = ~ \kappa_n \, \dot{X}_n \, \delta\left(r^* - X_n\left(t\right)\right) \, .
\end{equation}

\paragraph{The Gauss function.} We now solve \eqref{eqn:clGauss} for this current. For radial motion the transverse current vanishes, so $J^{+}_{\ell m} = 0$, and by \eqref{eqn:chiaSoln} we may set $\rho_{\ell m} = 0$. The mixed components of the Levi-Civita tensor are ${\epsilon_t}^{r^*} = \eta^{r^* r^*}\epsilon_{t r^*} = 1$ and ${\epsilon_{r^*}}^{t} = \eta^{tt}\epsilon_{r^* t} = 1$. Therefore \eqref{eqn:clGauss} becomes $\partial_t G_{\ell m} = r^2 J^{\ell m}_{r^*}$ and $\partial_{r^*} G_{\ell m} = r^2 J^{\ell m}_t$. With \eqref{eqn:clReducedComponents},
\begin{equation}
    \partial_t G_{\ell m} ~ = ~ \kappa_n \dot{X}_n \, \delta\left(r^* - X_n\right) \, , \qquad \partial_{r^*} G_{\ell m} ~ = ~ - \kappa_n \, \delta\left(r^* - X_n\right) \, .
\end{equation}
Both equations are solved by a step function, as one checks by differentiating. For several charges,
\begin{equation}\label{eqn:clGaussFunction}
    G_{\ell m} ~ = ~ \sum_n \kappa_n \, \theta\left(X_n\left(t\right) - r^*\right) \, ,
\end{equation}
up to an additive constant that drops out of the differences below. The Gauss function of a charge is $\kappa_n$ at radii inside the charge and zero outside it.

\paragraph{The relation between $e$ and $q$.} Consider a surface of constant $r^*$, and let $\Delta G_{\ell m}$ be the value of $G_{\ell m}$ on it at late times minus its value at early times. A charge that crosses the surface moving outward is first inside it and then outside it, and \eqref{eqn:clGaussFunction} changes from zero to $\kappa_n$. A charge that crosses moving inward changes it from $\kappa_n$ to zero. Writing $\sigma_n$ for the sign of the radial velocity $\dot{X}_n$,
\begin{equation}\label{eqn:clDeltaGCrossing}
    \Delta G_{\ell m} ~ = ~ \sigma_n \kappa_n \, .
\end{equation}
In \cite{Feleppa:2026inb} the flux-weighted charge that has crossed the surface is defined as $\mathcal{Q}_{\ell m} \coloneqq - \Delta G_{\ell m}$, and a particle of charge $q_n$ on the branch $\sigma_n$ at the angle $\Omega_n$ contributes $\sigma_n q_n Y_{\ell m}\left(\Omega_n\right)$ to it. Comparing with \eqref{eqn:clDeltaGCrossing} gives
\begin{equation}\label{eqn:clKappa}
    \kappa_n ~ = ~ - \, q_n Y_{\ell m}\left(\Omega_n\right) \, , \qquad \text{that is} \qquad e_n ~ = ~ - \, q_n \, .
\end{equation}
The sign is a matter of convention. In \cite{Feleppa:2026inb} the scalar modes created by $c^\dagger$ have $J_t > 0$, and therefore $J^t < 0$.

\subsection{The motion of a charge near the horizon}\label{sec:clKinematics}

The source of the radial electric flux will turn out to depend on the velocity and the acceleration of the charge. We therefore need its equation of motion. A free charge of mass $m$ moves on a geodesic of \eqref{eqn:metric}, which we may take to lie in the plane $\theta = \pi/2$. It has a conserved Killing energy and a conserved angular momentum,
\begin{equation}\label{eqn:clConserved}
    E_n ~ = ~ m \, f\left(r\right) \dfrac{\mathrm{d}t}{\mathrm{d}\tau} \, , \qquad L_n ~ = ~ m \, r^2 \, \dfrac{\mathrm{d}\varphi}{\mathrm{d}\tau} \, ,
\end{equation}
and its four-velocity is normalised, $g_{\mu\nu}U^\mu U^\nu = -1$, which reads
\begin{equation}\label{eqn:clNormalisation}
    f\left(r\right)\left[ - \left(\dfrac{\mathrm{d}t}{\mathrm{d}\tau}\right)^2 + \left(\dfrac{\mathrm{d}r^*}{\mathrm{d}\tau}\right)^2 \right] + r^2\left(\dfrac{\mathrm{d}\varphi}{\mathrm{d}\tau}\right)^2 ~ = ~ - 1 \, .
\end{equation}
Dividing \eqref{eqn:clNormalisation} by $f\left(r\right)\left(\mathrm{d}t/\mathrm{d}\tau\right)^2$ and eliminating $\mathrm{d}t/\mathrm{d}\tau$ and $\mathrm{d}\varphi/\mathrm{d}\tau$ with \eqref{eqn:clConserved} gives the radial velocity,
\begin{equation}\label{eqn:scalarMass}
    \dot{X}^2_n ~ = ~ 1 - \dfrac{m^2_{\ell_n}\left(X_n\right)}{E^2_n} \, , \qquad m^2_{\ell_n}\left(r^*\right) ~ \coloneqq ~ f\left(r\right)\left(\dfrac{L^2_n}{r^2} + m^2\right) \, .
\end{equation}
This is the dispersion relation of the hard scalars of \cite{Feleppa:2026inb}, in which $L^2_n$ is replaced by $\ell_n\left(\ell_n+1\right) + 1$ for the partial wave $\ell_n$ of the particle. Differentiating \eqref{eqn:scalarMass} with respect to $t$ and dividing by $2\dot{X}_n$ gives the acceleration, so that
\begin{equation}\label{eqn:clKinematics}
    1 - \dot{X}^2_n ~ = ~ \dfrac{m^2_{\ell_n}\left(X_n\right)}{E^2_n} \, , \qquad \ddot{X}_n ~ = ~ - \, \dfrac{1}{2E^2_n}\,\dfrac{\mathrm{d}m^2_{\ell_n}}{\mathrm{d}r^*}\left(X_n\right) \, .
\end{equation}
Near the horizon $f\left(r\right) \simeq e^{r^*/R}$, so both quantities in \eqref{eqn:clKinematics} vanish exponentially in $r^*$. The same holds for the angular velocity, which by \eqref{eqn:clConserved} is $\mathrm{d}\varphi/\mathrm{d}t = f\left(r\right)L_n/r^2E_n$. This justifies the radial motion assumed in \secref{sec:clCurrent}.

A charge near the horizon therefore moves on a radial null ray, up to corrections of order $f\left(r\right)$. Its velocity is $\dot{X}_n = \sigma_n$, where $\sigma_n = +1$ if it moves outward along a ray of constant $u$ and $\sigma_n = -1$ if it moves inward along a ray of constant $v$. We call such a charge a leg, and refer to $\sigma_n$ as its branch.

\subsection{The source of the radial electric flux}\label{sec:clSource}

We now evaluate the right-hand side of \eqref{eqn:clCurl}, which we denote by
\begin{equation}\label{eqn:clSourceDef}
    S_{\ell m} ~ \coloneqq ~ \epsilon^{ab}\partial_a\left(r^2 J^{\ell m}_b\right) ~ = ~ - \, \partial_t\left(r^2 J^{\ell m}_{r^*}\right) + \partial_{r^*}\left(r^2 J^{\ell m}_t\right) \, .
\end{equation}
The second form uses $\epsilon^{t r^*} = \eta^{tt}\eta^{r^* r^*}\epsilon_{t r^*} = -1$. For a single charge we insert \eqref{eqn:clReducedComponents}. The two terms are
\begin{align}
    \partial_{r^*}\left(r^2 J^{\ell m}_t\right) ~ &= ~ - \, \kappa_n \, \delta'\left(r^* - X_n\right) \, , \nonumber \\
    \partial_t\left(r^2 J^{\ell m}_{r^*}\right) ~ &= ~ \kappa_n \Big[ \ddot{X}_n \, \delta\left(r^* - X_n\right) - \dot{X}^2_n \, \delta'\left(r^* - X_n\right) \Big] \, ,
\end{align}
where the prime is a derivative with respect to $r^*$, and in the second line we used the identity $\partial_t\delta\left(r^* - X_n\left(t\right)\right) = - \dot{X}_n\,\delta'\left(r^* - X_n\right)$. Their difference is
\begin{equation}\label{eqn:clCurlPointCharge}
    S_{\ell m} ~ = ~ - \, \kappa_n \Big[ \ddot{X}_n \, \delta\left(r^* - X_n\right) + \left(1 - \dot{X}^2_n\right)\delta'\left(r^* - X_n\right) \Big] \, .
\end{equation}
A charge sources the radial electric flux only through its acceleration and through the departure of its velocity from that of light. By \eqref{eqn:clKinematics} both terms are of order $m^2_{\ell_n}/E^2_n$, and a leg does not source the flux at all.

\subsection{A free leg}\label{sec:clFreeLeg}

The simplest case is a single leg that does not scatter. Its source \eqref{eqn:clCurlPointCharge} vanishes, and with no incoming radiation the solution of \eqref{eqn:clCurl} is $\mathcal{E}_{\ell m} = 0$. The Moncrief variable then follows from \eqref{eqn:clPsiFromEG}, \eqref{eqn:clGaussFunction} and \eqref{eqn:clKappa},
\begin{equation}\label{eqn:clFreeLeg}
    \mathcal{E}_{\ell m} ~ = ~ 0 \, , \qquad \ell\left(\ell+1\right)\Psi_{\ell m} ~ = ~ - \, G_{\ell m} ~ = ~ q_n Y_{\ell m}\left(\Omega_n\right) \theta\left(X_n\left(t\right) - r^*\right) \, .
\end{equation}
The field of a leg has no radial electric flux. It is a step in $\Psi_{\ell m}$ across the worldline. For a leg on the branch $\sigma_n = +1$, which moves on a ray $u = u_n$, the step is $\theta\left(u - u_n\right)$. For a leg on the branch $\sigma_n = -1$, on a ray $v = v_n$, it is $\theta\left(v_n - v\right)$. On a surface of constant $r^*$ the first changes from zero to one between early and late times, and the second from one to zero. The endpoint difference of the Moncrief variable is therefore
\begin{equation}\label{eqn:clFreeLegMemory}
    \Delta\Psi_{\ell m} ~ = ~ \dfrac{\sigma_n q_n Y_{\ell m}\left(\Omega_n\right)}{\ell\left(\ell+1\right)} \, ,
\end{equation}
which is the Coulomb memory of a crossing charge found in \cite{Feleppa:2026inb}. It is the electromagnetic counterpart of the Dray--'t Hooft shift \cite{Dray:1984ha, tHooft:1996rdg}.

\subsection{A scattering process}\label{sec:clProcess}

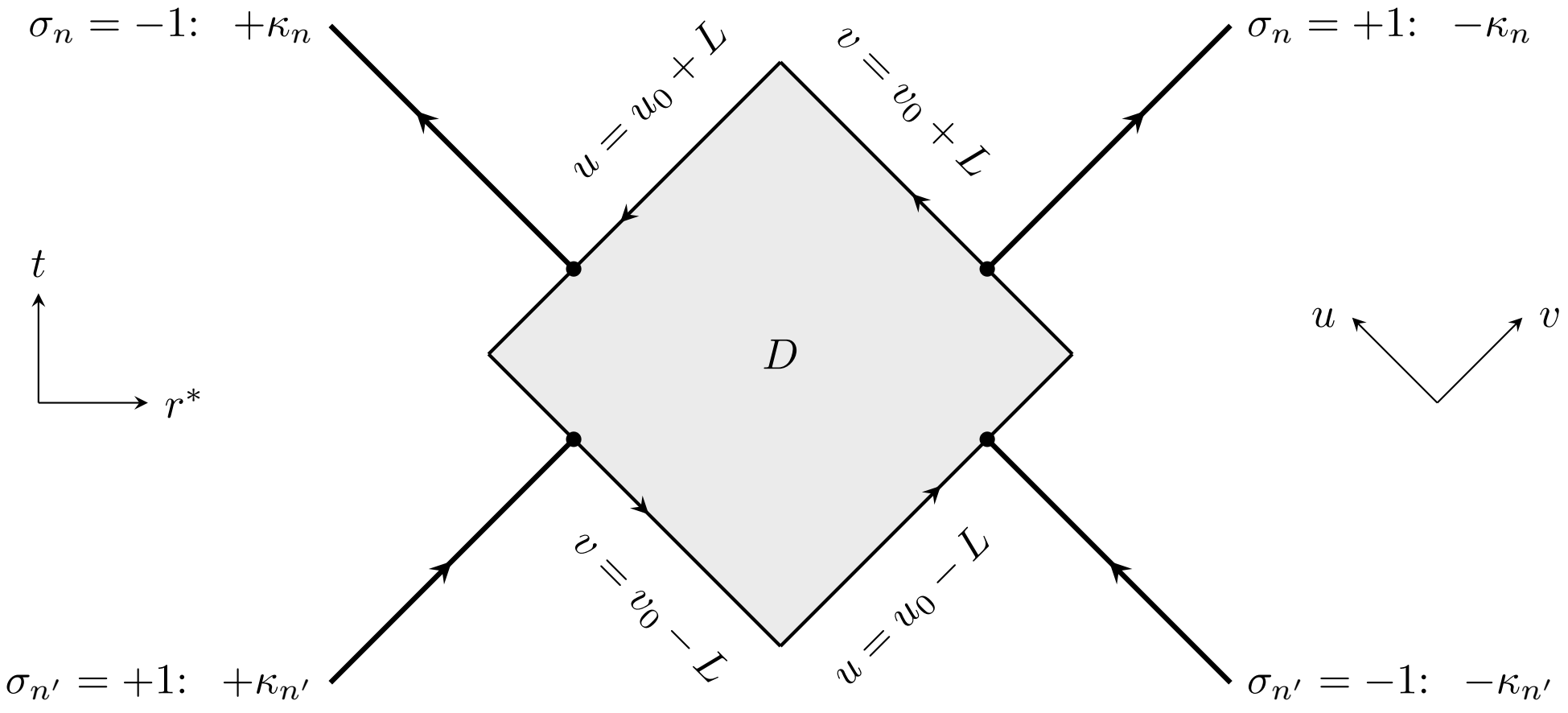
\begin{figure}[h!]
\centering
\begin{tikzpicture}[x=1cm, y=1cm, >=stealth, font=\small]
  \fill[black!8] (0,-2.4) -- (2.4,0) -- (0,2.4) -- (-2.4,0) -- cycle;
  \node at (0,0) {$D$};
  \foreach \a/\b/\c/\d in {0/-2.4/2.4/0, 2.4/0/0/2.4, 0/2.4/-2.4/0, -2.4/0/0/-2.4}
    \draw[thick, postaction={decorate, decoration={markings, mark=at position 0.55 with {\arrow{>}}}}] (\a,\b) -- (\c,\d);
  \draw[very thick, postaction={decorate, decoration={markings, mark=at position 0.5 with {\arrow{>}}}}] (-3.7,-2.7) -- (-1.7,-0.7);
  \draw[very thick, postaction={decorate, decoration={markings, mark=at position 0.5 with {\arrow{>}}}}] (3.7,-2.7) -- (1.7,-0.7);
  \draw[very thick, postaction={decorate, decoration={markings, mark=at position 0.65 with {\arrow{>}}}}] (1.7,0.7) -- (3.7,2.7);
  \draw[very thick, postaction={decorate, decoration={markings, mark=at position 0.65 with {\arrow{>}}}}] (-1.7,0.7) -- (-3.7,2.7);
  \foreach \p in {(-1.7,-0.7),(1.7,-0.7),(1.7,0.7),(-1.7,0.7)} \fill \p circle (1.8pt);
  \node[rotate=-45] at (1.08,2.08) {$v = v_0 + L$};
  \node[rotate=45]  at (-1.08,2.08) {$u = u_0 + L$};
  \node[rotate=-45] at (-1.08,-2.08) {$v = v_0 - L$};
  \node[rotate=45]  at (1.08,-2.08) {$u = u_0 - L$};
  \node[right] at (3.7,2.7) {$\sigma_n = +1$:~ $-\kappa_n$};
  \node[left]  at (-3.7,2.7) {$\sigma_n = -1$:~ $+\kappa_n$};
  \node[left]  at (-3.7,-2.7) {$\sigma_{n'} = +1$:~ $+\kappa_{n'}$};
  \node[right] at (3.7,-2.7) {$\sigma_{n'} = -1$:~ $-\kappa_{n'}$};
  \draw[->] (5.4,-0.4) -- (6.1,0.3) node[right] {$v$};
  \draw[->] (5.4,-0.4) -- (4.7,0.3) node[left] {$u$};
  \draw[->] (-6.1,-0.4) -- (-5.2,-0.4) node[right] {$r^*$};
  \draw[->] (-6.1,-0.4) -- (-6.1,0.5) node[above] {$t$};
\end{tikzpicture}
\caption{The region $D$ of a scattering process and its boundary, which is traversed counterclockwise. Two legs enter through the lower edges and two leave through the upper edges, one on each branch. Each leg is labelled by its branch and by its contribution to the line integral \eqref{eqn:clStokes}. The arrows on the right show the directions in which $u$ and $v$ increase.}
\label{fig:clRegion}
\end{figure}

We now let the charges interact. We make no assumption about the hard process beyond its being confined to a finite region. Let $D$ be the region $\left|u - u_0\right| < L$, $\left|v - v_0\right| < L$ around the event $x_0 = \left(t_0, r^*_0\right)$, with $L$ of order $1/E_p$ for a process of energy $E_p$. Inside $D$ the current is arbitrary. Outside $D$ the charges are legs: charges $q_{n'}$ enter $D$ on the branches $\sigma_{n'}$ at the angles $\Omega_{n'}$, and charges $q_n$ leave it on the branches $\sigma_n$ at the angles $\Omega_n$. We call the former incoming and the latter outgoing legs. These words refer to the process and not to the radial direction of a leg, which is given by its branch. The region and its legs are drawn in \figref{fig:clRegion}.

By \eqref{eqn:clCurlPointCharge} a charge sources the flux only where it accelerates or moves more slowly than light. A leg does neither, so outside $D$ the source $S_{\ell m}$ vanishes, up to the terms of order $m^2_{\ell_n}/E^2_n$ in \eqref{eqn:clCurlPointCharge}, which we treat in \secref{sec:clLegMasses}. For a leg that moves outward these terms remain small only until it approaches its turning point, to which we return in \secref{sec:clLateTimes}. Inside $D$ the charges interact and the source does not vanish. What the process radiates is then governed by the integral of $S_{\ell m}$ over $D$. By \eqref{eqn:clSourceDef} the source is a curl. Green's theorem then turns its integral over $D$ into a line integral over the boundary,
\begin{equation}\label{eqn:clStokes}
    \int_D \mathrm{d}t \, \mathrm{d}r^* \, S_{\ell m} ~ = ~ \oint_{\partial D} r^2 J^{\ell m}_a \, \mathrm{d}x^a ~ = ~ \oint_{\partial D} \Big( r^2 J^{\ell m}_t \, \mathrm{d}t + r^2 J^{\ell m}_{r^*} \, \mathrm{d}r^* \Big) \, .
\end{equation}
The boundary is traversed counterclockwise, with $r^*$ increasing to the right and $t$ upward as in \figref{fig:clRegion}. The interior of $D$ has dropped out. On the boundary the current is that of the legs, which are null rays, and it is simplest in the null coordinates. A leg on the branch $\sigma_n = +1$ moves on a ray $u = u_n$, so that $X_n\left(t\right) = t - u_n$ and $\delta\left(r^* - X_n\right) = \delta\left(u - u_n\right)$. With $\dot{X}_n = 1$ the two components \eqref{eqn:clReducedComponents} combine into $- \mathrm{d}t + \mathrm{d}r^* = - \mathrm{d}u$. A leg on the branch $\sigma_n = -1$ moves on a ray $v = v_n$. For it $\delta\left(r^* - X_n\right) = \delta\left(v - v_n\right)$, and with $\dot{X}_n = -1$ the combination is $- \mathrm{d}t - \mathrm{d}r^* = - \mathrm{d}v$. Hence
\begin{equation}\label{eqn:clBoundaryIntegrand}
    r^2 J^{\ell m}_a \, \mathrm{d}x^a ~ = ~
    \begin{cases}
    - \, \kappa_n \, \delta\left(u - u_n\right) \mathrm{d}u \, , & \sigma_n = +1 \, , \\[0.3em]
    - \, \kappa_n \, \delta\left(v - v_n\right) \mathrm{d}v \, , & \sigma_n = -1 \, .
    \end{cases}
\end{equation}
Here $\mathrm{d}u$ and $\mathrm{d}v$ are the changes of $u$ and $v$ along the boundary, in the direction in which it is traversed. A leg on the branch $\sigma_n = +1$ therefore contributes $- \kappa_n$ if $u$ increases along the boundary at the point where the leg crosses it, and $+ \kappa_n$ if $u$ decreases there. The same holds for a leg on the branch $\sigma_n = -1$, with $v$ in place of $u$.

The four cases are shown in \figref{fig:clRegion}. A leg on the branch $+1$ moves on a ray of constant $u$, so it crosses one of the two edges of constant $v$. An outgoing leg crosses the upper right edge, where $u$ increases in the direction of traversal, and contributes $- \kappa_n$. An incoming leg crosses the lower left edge, where $u$ decreases, and contributes $+ \kappa_{n'}$. For the branch $-1$ the roles of $u$ and $v$ are exchanged. An outgoing leg crosses the upper left edge, where $v$ decreases, and contributes $+ \kappa_n$, while an incoming leg crosses the lower right edge, where $v$ increases, and contributes $- \kappa_{n'}$. In all four cases an outgoing leg contributes $- \sigma_n\kappa_n$ and an incoming leg $+ \sigma_{n'}\kappa_{n'}$.

Adding them and using \eqref{eqn:clKappa}, we find
\begin{equation}\label{eqn:clVertexSource}
    \int_D \mathrm{d}t \, \mathrm{d}r^* \, S_{\ell m} ~ = ~ \Delta\mathcal{Q}_{\ell m}  \, , \qquad \Delta\mathcal{Q}_{\ell m} ~ \coloneqq ~ \mathcal{Q}^{\text{out}}_{\ell m} - \mathcal{Q}^{\text{in}}_{\ell m} \, ,
\end{equation}
with $\mathcal{Q}^{\text{out}}_{\ell m} = \sum_{n}\sigma_n q_n Y_{\ell m}\left(\Omega_n\right)$ and $\mathcal{Q}^{\text{in}}_{\ell m}$ the same sum over the incoming legs. The line integral does not depend on the velocities of the legs, as we show in \secref{sec:clLegMasses}, so this holds for legs with masses as well.

The total source of the radial electric flux is the change in the flux-weighted charge, which is the eigenvalue of the hard charge of \cite{Feleppa:2026inb} on the in- and out-states. It is fixed by the legs alone. On scales large compared with $L$ the source is $\Delta\mathcal{Q}_{\ell m}\,\delta^2\left(x - x_0\right)$, which is the near-horizon counterpart of the statement that the low-frequency current in flat space is $\sum_n q_n p^\mu_n/p_n\cdot k$. Conservation of charge in $D$ was not used. It is needed for \eqref{eqn:clGauss} to be integrable, not for \eqref{eqn:clCurl}.

To find the field that this source radiates, we need the retarded Green function of the operator in \eqref{eqn:clCurl}. We construct it in the next section.

\section{The retarded Green function}\label{sec:clGreen}

The radial electric flux obeys \eqref{eqn:clCurl}, with a source whose integral we now know. With no incoming radiation its solution is
\begin{equation}\label{eqn:clRetardedSolution}
    \mathcal{E}_{\ell m}\left(x\right) ~ = ~ \int \mathrm{d}t' \, \mathrm{d}r^{*\prime} \, G_{\text{ret}}\left(x ; x'\right) S_{\ell m}\left(x'\right) \, ,
\end{equation}
where $x = \left(t, r^*\right)$ and the retarded Green function is the solution of
\begin{equation}\label{eqn:clGretDef}
    \left(\Box_\eta - \mu^2_\ell\left(r^*\right)\right) G_{\text{ret}}\left(x ; x'\right) ~ = ~ \delta\left(t - t'\right)\delta\left(r^* - r^{*\prime}\right)
\end{equation}
that vanishes for $t < t'$. In this section we construct it for the near-horizon potential. With $r \simeq R$ and $f\left(r\right) \simeq e^{r^*/R}$ in \eqref{eqn:clCurl}, this potential is
\begin{equation}\label{eqn:clPotential}
    \mu^2_\ell\left(r^*\right) ~ = ~ \dfrac{\ell\left(\ell+1\right)}{R^2}\,e^{r^*/R} \, .
\end{equation}
It vanishes towards the horizon and grows exponentially away from it. We first find the Green function in closed form, by a change of coordinates that turns \eqref{eqn:clGretDef} into the equation of a field of constant mass. We then read off its behaviour in the regimes we need, and finally derive its form in frequency space, which shows how a wave is reflected by the potential.

\subsection{Reduction to a field of constant mass}\label{sec:clReduction}

We begin by writing \eqref{eqn:clGretDef} in the null coordinates $u = t - r^*$ and $v = t + r^*$. Since $\partial_t = \partial_u + \partial_v$ and $\partial_{r^*} = \partial_v - \partial_u$, and since $\mathrm{d}t\,\mathrm{d}r^* = \tfrac{1}{2}\,\mathrm{d}u\,\mathrm{d}v$,
\begin{equation}\label{eqn:clNullForms}
    \Box_\eta ~ = ~ - 4\,\partial_u\partial_v \, , \qquad \delta\left(t - t'\right)\delta\left(r^* - r^{*\prime}\right) ~ = ~ 2\,\delta\left(u - u'\right)\delta\left(v - v'\right) \, .
\end{equation}
We now define the coordinates
\begin{equation}\label{eqn:clKruskal}
    U ~ \coloneqq ~ - \, 2R \, e^{-u/2R} \, , \qquad V ~ \coloneqq ~ 2R \, e^{v/2R} \, ,
\end{equation}
for which $\partial_u = e^{-u/2R}\partial_U$ and $\partial_v = e^{v/2R}\partial_V$. The product of the two exponentials is $e^{\left(v-u\right)/2R} = e^{r^*/R}$, which is the factor that appears in the potential \eqref{eqn:clPotential}. The wave operator and the delta functions therefore become
\begin{align}\label{eqn:clConformal}
    \Box_\eta - \mu^2_\ell ~ &= ~ e^{r^*/R}\left( - 4\,\partial_U\partial_V - M^2\right) \, , \qquad M ~ \coloneqq ~ \dfrac{\sqrt{\ell\left(\ell+1\right)}}{R} \, , \nonumber \\
    \delta\left(u - u'\right)\delta\left(v - v'\right) ~ &= ~ e^{r^{*\prime}/R} \, \delta\left(U - U'\right)\delta\left(V - V'\right) \, .
\end{align}
The delta functions set $r^* = r^{*\prime}$, so the two exponential factors cancel in \eqref{eqn:clGretDef}, and with \eqref{eqn:clNullForms} it becomes
\begin{equation}\label{eqn:clGretKruskal}
    \left( - 4\,\partial_U\partial_V - M^2\right) G_{\text{ret}} ~ = ~ 2\,\delta\left(U - U'\right)\delta\left(V - V'\right) \, .
\end{equation}
This is the equation for the Green function of a field of constant mass $M$ in two-dimensional flat space with null coordinates $\left(U, V\right)$. The reason is that the near-horizon geometry is Rindler space times a sphere of radius $R$. The coordinates \eqref{eqn:clKruskal} are the Kruskal coordinates, in which the Rindler factor is flat, and $M$ is the momentum of the partial wave on the sphere.

\subsection{The exact Green function}\label{sec:clExactGreen}

The solution of \eqref{eqn:clGretKruskal} is a Bessel function inside the future light cone of the source. To see this, let us introduce the coordinate differences $a \coloneqq U-U'$, $b \coloneqq V-V'$, and $s \coloneqq ab$. The causal future of the source is the region $a \geq 0$, $b \geq 0$. Since $s$ is invariant under boosts, we seek a solution of the form
\begin{equation}
    G_{\mathrm{ret}}(U,V;U',V') ~  = ~ \theta(a)\theta(b)\,F(ab) \, ,
\end{equation}
with $F$ smooth at $s=0$. Differentiating first with respect to $b$ gives
\begin{equation}
    \partial_b G_{\mathrm{ret}} ~ = ~ \theta(a)\delta(b)\,F(0) + \theta(a)\theta(b)\,aF'(s) \, .
\end{equation}
Differentiating with respect to \(a\) and using $a\delta(a)=0$, we find
\begin{equation}
    \partial_a\partial_b G_{\mathrm{ret}} ~ = ~ F(0)\,\delta(a)\delta(b) + \theta(a)\theta(b)\bigl[F'(s)+sF''(s)\bigr] \, .
\end{equation}
Since $\partial_U\partial_V=\partial_a\partial_b$, matching the coefficient of \(\delta(a)\delta(b)\) fixes the normalisation as $F(0) = - \frac{1}{2}$. In the interior of the future light cone, $F$ satisfies
\begin{equation}
    s F''(s) + F'(s) + \dfrac{M^2}{4} F(s) ~ = ~ 0 \, .
\end{equation}
For $M>0$, setting $z=M\sqrt{s}$ and $F(s) = \phi(z)$ gives the Bessel equation of order zero,
\begin{equation}
    z^2 \phi''(z) + z \phi'(z) + z^2 \phi(z) ~ = ~ 0 \, .
\end{equation}
Regularity at $z=0$ excludes $Y_0(z)$. Since $J_0(0) = 1$, the normalisation at the source gives $F(s)=-\tfrac12 J_0(M\sqrt{s})$. Thus
\begin{equation}\label{eqn:clGretFlat}
    G_{\mathrm{ret}}(U,V;U',V') ~ = ~ - \dfrac{1}{2} \, \theta(U-U') \theta(V-V') \, J_0 \!\left( M \sqrt{(U-U') (V-V')} \right) \, .
\end{equation}
The expression is understood to vanish outside the causal future of the source. For $M=0$, it reduces to $G_{\mathrm{ret}}=-\tfrac12\,\theta(a)\theta(b)$.

Returning to the coordinates $u$ and $v$ with \eqref{eqn:clKruskal}, we have $\theta\left(a\right)\theta\left(b\right) = \theta\left(u - u'\right)\theta\left(v - v'\right)$, and the Green function is
\begin{align}\label{eqn:clGretExact}
    G_{\text{ret}}\left(x ; x'\right) ~ &= ~ - \, \dfrac{1}{2} \, \theta\left(u - u'\right)\theta\left(v - v'\right) J_0\left(z\right) \, , \nonumber \\
    z ~ &= ~ 2\sqrt{\ell\left(\ell+1\right)} \, \Big[ \left(e^{-u'/2R} - e^{-u/2R}\right)\left(e^{v/2R} - e^{v'/2R}\right) \Big]^{1/2} \, .
\end{align}
It is exact for the potential \eqref{eqn:clPotential}.

\subsection{Regimes of the Green function}\label{sec:clRegimes}

The Green function \eqref{eqn:clGretExact} depends on the source point $x'$ and the field point $x$ only through $z$. By \eqref{eqn:clGretFlat}, $z = M\sqrt{\left(U - U'\right)\left(V - V'\right)}$ is the momentum of the partial wave on the sphere multiplied by the invariant interval between the two points. It measures whether the wave has travelled far enough to feel the potential. Two regimes of $z$ are used below. In both, the situation we have in mind is the following. The source is near the horizon, in the region $D$ of \figref{fig:clRegion}. The field point lies in its future light cone, on a surface of constant $r^*$ that is also near the horizon, and the field is observed on this surface as time goes on.

\paragraph{Before the potential is felt.} For $z \ll 1$ the Bessel function is $J_0\left(z\right) \simeq 1 - z^2/4$, and to leading order
\begin{equation}\label{eqn:clGretPlateau}
    G_{\text{ret}}\left(x ; x'\right) ~ \simeq ~ - \, \dfrac{1}{2} \, \theta\left(u - u'\right)\theta\left(v - v'\right) \, .
\end{equation}
This is the Green function of the massless field. It is constant inside the future light cone of the source. The separations $u - u'$ and $v - v'$ need not be small for this, and each may be large compared with $R$. To see when it applies, note that the first bracket in \eqref{eqn:clGretExact} is smaller than $e^{-u'/2R}$ and the second is smaller than $e^{v/2R}$. Hence
\begin{equation}\label{eqn:clPlateauBound}
    z ~ \leq ~ 2\sqrt{\ell\left(\ell+1\right)}\,e^{\left(v - u'\right)/4R} ~ = ~ 2R\,\mu_\ell\!\left(\dfrac{v - u'}{2}\right) \, .
\end{equation}
The right-hand side has a simple geometric meaning. The Green function $G_{\text{ret}}\left(x ; x'\right)$ can depend on the potential only inside the causal diamond between the two points, which is the intersection of the future light cone of $x'$ with the past light cone of $x$. This diamond is not the region $D$. Only its lower tip, the source point, lies in $D$, and the field point may be far from it. The outermost corner of the diamond is at $r^*_{\max} = \left(v - u'\right)/2$, where the outgoing ray through the source meets the ingoing ray through the field point. It lies at a larger radius than both points, on the side away from the horizon. Since the potential grows with $r^*$, it takes its largest value in the diamond at this corner. By \eqref{eqn:clPlateauBound}, $z \leq 2R\,\mu_\ell\left(r^*_{\max}\right)$, so the massless form \eqref{eqn:clGretPlateau} holds whenever $2R\,\mu_\ell\left(r^*_{\max}\right) \ll 1$. On a surface of constant $r^*$ the corner moves outward as the time of observation increases, by half the elapsed time. The massless form therefore holds on the surface only for a limited time.

\paragraph{Late times.} For $z \gg 1$ the Bessel function is $J_0\left(z\right) \simeq \sqrt{2/\pi z}\,\cos\left(z - \pi/4\right)$. We keep the source point fixed and let the time $t$ of the field point grow at a fixed radius. Both $u - u'$ and $v - v'$ then become large compared with $R$. In the first bracket of \eqref{eqn:clGretExact}, $e^{-u/2R}$ becomes negligible compared with $e^{-u'/2R}$, and in the second $e^{v'/2R}$ becomes negligible compared with $e^{v/2R}$. The bound \eqref{eqn:clPlateauBound} is then saturated,
\begin{equation}\label{eqn:clGretLate}
    z ~ \simeq ~ 2\sqrt{\ell\left(\ell+1\right)}\,e^{\left(t + r^* - u'\right)/4R} \, .
\end{equation}
The amplitude of the Bessel function is $\sqrt{2/\pi z}$, which decays as $e^{-t/8R}$. Its phase is $z$, which changes at the rate $\mathrm{d}z/\mathrm{d}t = z/4R$, so the Green function oscillates with an exponentially growing frequency. Its average over a fixed interval of time is smaller than the amplitude by a further factor of order $1/z$, and tends to zero. The constant value \eqref{eqn:clGretPlateau} is therefore temporary: at a given radius the Green function returns to zero. This does not mean that the radiation is lost. It is reflected and passes the field point a second time, with the opposite sign, as we show in \secref{sec:clLateTimes}.

\paragraph{Short separations.} A third form of \eqref{eqn:clGretExact} is not needed below, but it makes contact with \cite{Feleppa:2026inb}. For $u - u' \ll R$ and $v - v' \ll R$ we factor $e^{-u'/2R}$ out of the first bracket of \eqref{eqn:clGretExact} and $e^{v'/2R}$ out of the second, and expand what remains to first order. The first bracket is then $e^{-u'/2R}\left(u - u'\right)/2R$ and the second is $e^{v'/2R}\left(v - v'\right)/2R$. Their product contains $e^{\left(v' - u'\right)/2R} = e^{r^{*\prime}/R}$, which is the exponential in the potential \eqref{eqn:clPotential} at the source, so that
\begin{equation}\label{eqn:clGretLocal}
    z ~ \simeq ~ \mu_\ell\left(r^{*\prime}\right)\sqrt{\left(u - u'\right)\left(v - v'\right)} \, .
\end{equation}
This is the Green function of a field of constant mass $\mu_\ell\left(r^{*\prime}\right)$. Over distances short compared with $R$ the potential may be held fixed at its value at the source, which is the dispersion relation used for the photon in \cite{Feleppa:2026inb}. Where the potential is negligible, $R\mu_\ell \ll 1$, such separations have $z \ll 1$ and the mass plays no role. The fixed mass matters only for a source further out, where $R\mu_\ell$ is not small.

The passage from the first regime to the second is the reflection of the wave by the potential. It is seen most directly in frequency space.

\subsection{Frequency space and the reflection by the potential}\label{sec:clFrequency}

The potential does not depend on time, so the Green function depends on $t - t'$ alone. We write
\begin{equation}\label{eqn:clFourier}
    G_{\text{ret}}\left(x ; x'\right) ~ = ~ \int \dfrac{\mathrm{d}\omega}{2\pi}\,e^{-i\omega\left(t - t'\right)}\,\widetilde{G}\left(\omega ; r^*, r^{*\prime}\right) \, ,
\end{equation}
where \eqref{eqn:clGretDef} implies
\begin{equation}\label{eqn:clFourierEquation}
	\left(\partial^2_{r^*} + \omega^2 - \mu^2_\ell\left(r^*\right)\right)\widetilde{G} ~ = ~ \delta\left(r^* - r^{*\prime}\right) \, .
\end{equation}
\paragraph{The homogeneous solutions.} In place of $r^*$ we use the variable $\xi\left(r^*\right) \coloneqq 2R\,\mu_\ell\left(r^*\right) = 2\sqrt{\ell\left(\ell+1\right)}\,e^{r^*/2R}$. Since $\partial_{r^*} = \left(\xi/2R\right)\partial_\xi$, the homogeneous equation is
\begin{equation}\label{eqn:clBesselEquation}
    \xi^2\,\partial^2_\xi \psi + \xi \,\partial_\xi \psi - \left(\xi^2 + \nu^2\right) \psi ~ = ~ 0 \, , \qquad \nu ~ \coloneqq ~ 2i\omega R \, .
\end{equation}
This is the modified Bessel equation of imaginary order. We need its solutions $I_{-\nu}\left(\xi\right)$ and $K_\nu\left(\xi\right)$, and their behaviour for small argument,
\begin{equation}\label{eqn:clSmallArgument}
    I_{-\nu}\left(\xi\right) ~ \simeq ~ \dfrac{1}{\Gamma\left(1 - \nu\right)}\left(\dfrac{\xi}{2}\right)^{-\nu} \, , \qquad K_\nu\left(\xi\right) ~ \simeq ~ \dfrac{1}{2}\left[ \Gamma\left(\nu\right)\left(\dfrac{\xi}{2}\right)^{-\nu} + \Gamma\left(-\nu\right)\left(\dfrac{\xi}{2}\right)^{\nu}\right] \, ,
\end{equation}
in which
\begin{equation}\label{eqn:clPowers}
    \left(\dfrac{\xi}{2}\right)^{\pm\nu} ~ = ~ \big[\ell\left(\ell+1\right)\big]^{\pm i\omega R}\,e^{\pm i\omega r^*} \, .
\end{equation}
Together with the factor $e^{-i\omega t}$ of \eqref{eqn:clFourier}, the solution $I_{-\nu}$ is, for $\xi \ll 1$, a wave $e^{-i\omega\left(t + r^*\right)}$. It is purely ingoing towards the horizon. The solution $K_\nu$ decays as $e^{-\xi}$ at large $\xi$, inside the potential.

\paragraph{The Green function.} The retarded Green function vanishes before the source acts. A wave coming out of the horizon would be present at arbitrarily early times near the horizon, so there is none. At radii smaller than that of the source the Green function is therefore proportional to the ingoing solution $I_{-\nu}$. At larger radii it must not grow inside the potential, and is proportional to $K_\nu$. Two conditions at $r^* = r^{*\prime}$ fix the solution. The first is that $\widetilde{G}$ is continuous there, since a jump would produce the derivative of a delta function on the left of \eqref{eqn:clFourierEquation}, whereas there is none on the right. The second follows by integrating \eqref{eqn:clFourierEquation} across $r^{*\prime}$: the derivative $\partial_{r^*}\widetilde{G}$ increases by one. Continuity is satisfied by a product of the two solutions, one evaluated at each point. With $\xi_<$ and $\xi_>$ the smaller and larger of $\xi\left(r^*\right)$ and $\xi\left(r^{*\prime}\right)$,
\begin{equation}\label{eqn:clGfreq}
    \widetilde{G}\left(\omega ; r^*, r^{*\prime}\right) ~ = ~ \dfrac{I_{-\nu}\left(\xi_<\right) K_{\nu}\left(\xi_>\right)}{W} ~ = ~ - \, 2R \, I_{-2i\omega R}\left(\xi_<\right) K_{2i\omega R}\left(\xi_>\right) \, .
\end{equation}
The constant $W$ is fixed by the second condition. It is the Wronskian $W = I_{-\nu}\,\partial_{r^*}K_\nu - K_\nu\,\partial_{r^*}I_{-\nu}$. The Wronskian of the two functions with respect to $\xi$ is $-1/\xi$, and $\partial_{r^*} = \left(\xi/2R\right)\partial_\xi$, so that $W = -1/2R$.

\paragraph{Where the potential is negligible.} The form \eqref{eqn:clGfreq} holds wherever the potential is exponential, including the radii at which the wave is turned back. We now take the source and the field point deep inside that region, at $\xi \ll 1$, where the potential is negligible. There the function $K_\nu$, which decays inside the potential, is the sum of the two plane waves in \eqref{eqn:clSmallArgument}: one travelling outward and one coming back. Inserting \eqref{eqn:clSmallArgument} and \eqref{eqn:clPowers} into \eqref{eqn:clGfreq}, and using $\Gamma\left(1 - \nu\right) = - \nu\,\Gamma\left(-\nu\right)$, the result is
\begin{equation}\label{eqn:clGfreqNH}
    \widetilde{G}\left(\omega ; r^*, r^{*\prime}\right) ~ \simeq ~ \dfrac{1}{2i\omega}\Big[ e^{i\omega\left|r^* - r^{*\prime}\right|} + \mathcal{R}\left(\omega\right) e^{-i\omega\left(r^* + r^{*\prime}\right)} \Big] \, ,
\end{equation}
where
\begin{equation}\label{eqn:clReflectionExact}
    \mathcal{R}\left(\omega\right) ~ = ~ \dfrac{\Gamma\left(2i\omega R\right)}{\Gamma\left(-2i\omega R\right)}\,\big[\ell\left(\ell+1\right)\big]^{-2i\omega R} \, .
\end{equation}
The first term is the wave that travels directly from the source to the field point. The second is the wave that leaves the source outward, is reflected by the potential, and returns on the ingoing branch, so that $\mathcal{R}\left(\omega\right)$ is the reflection coefficient. For real $\omega$ the two Gamma functions are complex conjugates and the last factor is a phase, so $\left|\mathcal{R}\right| = 1$. The reflection is total, because the potential \eqref{eqn:clPotential} grows without bound.

\paragraph{Low frequencies.} For $\omega R \ll 1$ we use $\Gamma\left(\nu\right) = \Gamma\left(1 + \nu\right)/\nu \simeq e^{-\gamma\nu}/\nu$, with $\gamma$ Euler's constant. The ratio of Gamma functions is then $- e^{-2\gamma\nu}$, and
\begin{equation}\label{eqn:clReflection}
    \mathcal{R}\left(\omega\right) ~ \simeq ~ - \, \exp\Big[ - 2i\omega R\,\ln\!\big(e^{2\gamma}\ell\left(\ell+1\right)\big)\Big] \, .
\end{equation}
A phase that is linear in $\omega$ is a shift in time. A wave of low frequency is therefore reflected with a change of sign, as it would be by a mirror at the radius $r^* = - R\ln\!\big(e^{2\gamma}\ell\left(\ell+1\right)\big)$, where $R\mu_\ell = e^{-\gamma}$. 

\paragraph{The time domain.} We now transform \eqref{eqn:clGfreqNH} back to time. The retarded prescription displaces the pole at $\omega = 0$ into the lower half plane, and for any real $c$
\begin{equation}\label{eqn:clStepTransform}
    \int \dfrac{\mathrm{d}\omega}{2\pi}\,e^{-i\omega\left(t - t'\right)}\,\dfrac{e^{i\omega c}}{2i\omega} ~ = ~ - \, \dfrac{1}{2}\,\theta\left(t - t' - c\right) \, .
\end{equation}
We apply this to the two terms of \eqref{eqn:clGfreqNH}. For the first, $c = \left|r^* - r^{*\prime}\right|$, and the step is at $t - t' = \left|r^* - r^{*\prime}\right|$. The condition $t - t' > \left|r^* - r^{*\prime}\right|$ is the pair of conditions $\left(t - t'\right) - \left(r^* - r^{*\prime}\right) > 0$ and $\left(t - t'\right) + \left(r^* - r^{*\prime}\right) > 0$, which are $u > u'$ and $v > v'$. The first term is therefore $- \tfrac{1}{2}\,\theta\left(u - u'\right)\theta\left(v - v'\right)$, the massless form \eqref{eqn:clGretPlateau}.

For the second term we use the low-frequency form \eqref{eqn:clReflection}. The term is then $- e^{i\omega c}/2i\omega$ with $c = - \left(r^* + r^{*\prime}\right) - 2R\ln\!\big(e^{2\gamma}\ell\left(\ell+1\right)\big)$, and by \eqref{eqn:clStepTransform} it is the step $+ \tfrac{1}{2}\,\theta\left(t - t' - c\right)$. Since $t + r^* = v$ and $t' - r^{*\prime} = u'$, its argument is $v - v_1$, with
\begin{equation}\label{eqn:clReturnRay}
    v_1 ~ \coloneqq ~ u' - 2R\,\ln\!\big(e^{2\gamma}\ell\left(\ell+1\right)\big) \, .
\end{equation}
The two terms together are $- \tfrac{1}{2}\,\theta\left(u - u'\right)\theta\left(v - v'\right) + \tfrac{1}{2}\,\theta\left(v - v_1\right)$. For points at which the potential is negligible this can be written more simply. Both points then lie inside the radius of the mirror, $\left|r^*\right| > R\ln\!\big(e^{2\gamma}\ell\left(\ell+1\right)\big)$. For the source point this gives $v_1 > v'$, so the second step comes after the first. For the field point it gives $u > u'$ whenever $v > v_1$, so the factor $\theta\left(u - u'\right)$ may be placed in front of both steps. On time scales long compared with $R$, on which \eqref{eqn:clReflection} applies, the Green function is therefore
\begin{equation}\label{eqn:clGretWithReturn}
    G_{\text{ret}}\left(x ; x'\right) ~ \simeq ~ - \, \dfrac{1}{2} \, \theta\left(u - u'\right) \Big[ \theta\left(v - v'\right) - \theta\left(v - v_1\right) \Big] \, .
\end{equation}
The Green function has the constant value $-1/2$ from the moment the ingoing ray $v = v'$ of the source passes the field point until the ray $v = v_1$ does, and vanishes afterwards. The outgoing front travels out to the radius at which $R\mu_\ell$ is of order one, is reflected there, and returns on the ingoing ray $v = v_1$. This is the late-time regime \eqref{eqn:clGretLate} seen at low resolution.

One caveat concerns the constant in \eqref{eqn:clReturnRay}. At the radius of reflection $f\left(r\right)$ is of order $1/\ell\left(\ell+1\right)$, so for small $\ell$ the potential is no longer exponential there. The change of sign does not depend on this, but the constant in $v_1$ then receives corrections of order $R/\ell\left(\ell+1\right)$, which we have not computed.

With the Green function in hand, we can find the field radiated by a scattering process.

\section{The radiated field and the soft theorem}\label{sec:clRadiated}

We now combine the source of \secref{sec:clPointCharges} with the Green function of \secref{sec:clGreen}. We first find the retarded field of a scattering process. From it we extract the field that the process radiates, which is the difference between the free fields after and before the process. Its Fourier transform is the classical soft theorem, which we then compare with the amplitude of \cite{Feleppa:2026inb}. Throughout this section we use the massless form \eqref{eqn:clGretPlateau} of the Green function, which holds before the radiation is reflected by the potential. The reflection is the subject of \secref{sec:clLateTimes}.

\subsection{The retarded field}\label{sec:clRetarded}

With no incoming radiation, the field is given by \eqref{eqn:clRetardedSolution}, and the source $S_{\ell m}$ is supported in the region $D$ of size $L$ around $x_0$, as discussed in \secref{sec:clProcess}. As a function of the source point $x'$, the Green function \eqref{eqn:clGretPlateau} takes only two values. It is $-1/2$ if $x'$ lies in the past light cone of the field point $x$, and zero otherwise. There are then two cases in which it may be taken out of the integral. If all of $D$ lies in the past light cone of $x$, that is for $u > u_0 + L$ and $v > v_0 + L$, the field is $-1/2$ times the integral of the source. By \eqref{eqn:clVertexSource} that integral is $\Delta\mathcal{Q}_{\ell m}$. If no part of $D$ lies in it, the field vanishes. Both cases are contained in
\begin{equation}\label{eqn:clRetardedField}
    \mathcal{E}_{\ell m}\left(x\right) ~ = ~ \Delta\mathcal{Q}_{\ell m} \, G_{\text{ret}}\left(x ; x_0\right) \, ,
\end{equation}
which is the field of the point source $\Delta\mathcal{Q}_{\ell m}\,\delta^2\left(x - x_0\right)$. It fails only within a distance $L$ of the two null rays through $x_0$, where part of $D$ is in the past light cone and part is not. With \eqref{eqn:clGretPlateau},
\begin{equation}\label{eqn:clPlateau}
    \mathcal{E}_{\ell m}\left(x\right) ~ = ~ - \, \dfrac{1}{2}\,\Delta\mathcal{Q}_{\ell m} \, \theta\left(u - u_0\right)\theta\left(v - v_0\right) \, .
\end{equation}
The radial electric flux vanishes outside the future light cone of the process and takes the constant value $-\Delta\mathcal{Q}_{\ell m}/2$ inside it. The cone has two fronts. One moves outward along $u = u_0$ and the other moves inward along $v = v_0$, and each has a width of order $L$.

\subsection{The radiated field}\label{sec:clOutFieldSection}

The retarded field \eqref{eqn:clPlateau} is not a free field, since it is sourced at $x_0$. To identify what the process radiates we compare two free fields. The in-field $\mathcal{E}^{\text{in}}_{\ell m}$ is the solution of the free equation that agrees with the field before the process, and the out-field $\mathcal{E}^{\text{out}}_{\ell m}$ is the one that agrees with it after the process. Here after the process means before the reflected wave returns, so that both are solutions of the massless equation. Both are obtained by subtracting from the field a solution that carries the same source. The retarded solution vanishes before the process, and the advanced one vanishes after it, so that
\begin{align}\label{eqn:clInOut}
    \mathcal{E}_{\ell m} ~ &= ~ \mathcal{E}^{\text{in}}_{\ell m} + \int \mathrm{d}t' \, \mathrm{d}r^{*\prime} \, G_{\text{ret}}\left(x ; x'\right) S_{\ell m}\left(x'\right) \nonumber \\
    &= ~ \mathcal{E}^{\text{out}}_{\ell m} + \int \mathrm{d}t' \, \mathrm{d}r^{*\prime} \, G_{\text{adv}}\left(x ; x'\right) S_{\ell m}\left(x'\right) \, .
\end{align}
Here $G_{\text{adv}}\left(x ; x'\right) = G_{\text{ret}}\left(x' ; x\right)$ is the advanced Green function, which obeys the same equation \eqref{eqn:clGretDef} and vanishes unless $x$ lies in the past light cone of $x'$. Each line defines one of the two free fields. In the first, the integral vanishes before the process, so $\mathcal{E}^{\text{in}}_{\ell m}$ is the field there. In the second, it vanishes after the process, so $\mathcal{E}^{\text{out}}_{\ell m}$ is the field there. The radiated field is the difference of the two free fields. Subtracting the two lines of \eqref{eqn:clInOut}, and using the point source of \eqref{eqn:clRetardedField}, 
\begin{equation}\label{eqn:clOutMinusIn}
    \mathcal{E}^{\text{out}}_{\ell m} - \mathcal{E}^{\text{in}}_{\ell m} ~ = ~ \Delta\mathcal{Q}_{\ell m}\,\Big[ G_{\text{ret}}\left(x ; x_0\right) - G_{\text{adv}}\left(x ; x_0\right) \Big] \, .
\end{equation}
In the massless form $G_{\text{adv}}\left(x ; x_0\right) = - \tfrac{1}{2}\,\theta\left(u_0 - u\right)\theta\left(v_0 - v\right)$, and therefore
\begin{align}\label{eqn:clOutField}
    \mathcal{E}^{\text{out}}_{\ell m} - \mathcal{E}^{\text{in}}_{\ell m} ~ &= ~ - \, \dfrac{1}{2}\,\Delta\mathcal{Q}_{\ell m} \Big[ \theta\left(u - u_0\right)\theta\left(v - v_0\right) - \theta\left(u_0 - u\right)\theta\left(v_0 - v\right) \Big] \nonumber \\
    &= ~ - \, \dfrac{1}{4}\,\Delta\mathcal{Q}_{\ell m} \Big[ \mathrm{sgn}\left(u - u_0\right) + \mathrm{sgn}\left(v - v_0\right) \Big] \, .
\end{align}
The second line follows from the first with $\theta\left(y\right) = \tfrac{1}{2}\left(1 + \mathrm{sgn}\,y\right)$. The radiated field is $-\Delta\mathcal{Q}_{\ell m}/2$ inside the future light cone of the process, $+\Delta\mathcal{Q}_{\ell m}/2$ inside its past light cone, and zero at spacelike separation.

The second line of \eqref{eqn:clOutField} is the sum of a function of $u$ and a function of $v$, as every solution of the massless equation is. We call them the outgoing and the ingoing branch of the radiated field,
\begin{equation}\label{eqn:clBranches}
    \mathcal{E}^{(+)}_{\ell m}\left(u\right) ~ \coloneqq ~ - \, \dfrac{1}{4}\,\Delta\mathcal{Q}_{\ell m}\,\mathrm{sgn}\left(u - u_0\right) \, , \qquad \mathcal{E}^{(-)}_{\ell m}\left(v\right) ~ \coloneqq ~ - \, \dfrac{1}{4}\,\Delta\mathcal{Q}_{\ell m}\,\mathrm{sgn}\left(v - v_0\right) \, .
\end{equation}
The sign function is $-1$ before $u_0$ and $+1$ after it. The outgoing branch is therefore $+\Delta\mathcal{Q}_{\ell m}/4$ for $u < u_0$ and $-\Delta\mathcal{Q}_{\ell m}/4$ for $u > u_0$, and it changes by $-\Delta\mathcal{Q}_{\ell m}/2$ across $u = u_0$. The ingoing branch changes by the same amount across $v = v_0$. We write $\Delta\mathcal{E}^{(\sigma)}_{\ell m}$ for the value of a branch after its step minus the value before it, so that
\begin{equation}\label{eqn:clBranchSteps}
    \Delta\mathcal{E}^{(+)}_{\ell m} ~ = ~ \Delta\mathcal{E}^{(-)}_{\ell m} ~ = ~ - \, \dfrac{1}{2}\,\Delta\mathcal{Q}_{\ell m} \, .
\end{equation}
The equality of the two steps did not use a dispersion relation for the photon. It is a property of the massless Green function in two dimensions, which is constant inside the light cone.

\subsection{The soft theorem}\label{sec:clSoftTheoremSection}

The soft theorem is the statement of \eqref{eqn:clBranches} in frequency space. Let $w_\sigma$ denote the null coordinate of the branch $\sigma$, so that $w_+ = u$ and $w_- = v$, and let $w_{+,0} = u_0$ and $w_{-,0} = v_0$. The derivative of a step is a delta function, $\partial_{w_\sigma}\mathcal{E}^{(\sigma)}_{\ell m} = - \tfrac{1}{2}\,\Delta\mathcal{Q}_{\ell m}\,\delta\left(w_\sigma - w_{\sigma, 0}\right)$, and its Fourier transform is
\begin{equation}\label{eqn:clSoftTheorem}
    \int \mathrm{d}w_\sigma \, e^{i\omega w_\sigma}\,\partial_{w_\sigma}\mathcal{E}^{(\sigma)}_{\ell m} ~ = ~ - \, \dfrac{1}{2}\,\Big( \mathcal{Q}^{\text{out}}_{\ell m} - \mathcal{Q}^{\text{in}}_{\ell m} \Big)\, e^{i\omega w_{\sigma, 0}} \, , \qquad \sigma ~ = ~ \pm \, .
\end{equation}
This is the classical soft theorem near the horizon. The radiative field on each branch is fixed by the flux-weighted charges of the incoming and outgoing legs, $\mathcal{Q}_{\ell m} = \sum_n\sigma_n q_n Y_{\ell m}\left(\Omega_n\right)$. The field is the same on the two branches. The right-hand side does not depend on the frequency except through a phase, which records where the process took place.

Two conditions on the frequency are implicit in \eqref{eqn:clSoftTheorem}. The steps have a width of order $L$, so the frequency must be small compared with $1/L$. The out-field was defined before the reflected wave returns, so the frequency must be large compared with the inverse of the return time. We make both conditions precise in \secref{sec:clLateTimes} and \secref{sec:clCorrections}.

\paragraph{Comparison with the amplitude.} In \cite{Feleppa:2026inb} the soft theorem was derived as a relation between scattering amplitudes. To compare, we express \eqref{eqn:clSoftTheorem} in terms of the oscillators used there. The radiative oscillators $b^{(\sigma)}_{\ell m}\left(\omega\right)$ of \cite{Feleppa:2026inb} are defined by the expansion of the free field $\mathcal{E}_{\ell m}/\ell\left(\ell+1\right)$. On each branch,
\begin{equation}\label{eqn:PsiModeExpansion}
    \partial_{w_\sigma}\mathcal{E}^{(\sigma)}_{\ell m} ~ = ~ \sqrt{\ell\left(\ell+1\right)} \int_0^\infty \dfrac{\mathrm{d}\omega}{2\pi}\,\sqrt{\dfrac{\omega}{2}}\,\Big[ b^{(\sigma)}_{\ell m}\left(\omega\right) e^{-i\omega w_\sigma} + b^{(\sigma)\dagger}_{\ell m}\left(\omega\right) e^{i\omega w_\sigma} \Big] \, .
\end{equation}
Multiplying by $e^{i\omega w_\sigma}$ with $\omega > 0$ and integrating over $w_\sigma$ selects the first term,
\begin{equation}\label{eqn:clOscillatorTransform}
    \int \mathrm{d}w_\sigma \, e^{i\omega w_\sigma}\,\partial_{w_\sigma}\mathcal{E}^{(\sigma)}_{\ell m} ~ = ~ \sqrt{\dfrac{\omega\,\ell\left(\ell+1\right)}{2}} \; b^{(\sigma)}_{\ell m}\left(\omega\right) \, .
\end{equation}
The left-hand side is that of \eqref{eqn:clSoftTheorem}. Equating the two right-hand sides,
\begin{equation}\label{eqn:clCoherent}
    b^{(\sigma)}_{\ell m}\left(\omega\right) ~ = ~ - \, \dfrac{\Delta\mathcal{Q}_{\ell m}}{\sqrt{2\,\omega\,\ell\left(\ell+1\right)}} \; e^{i\omega w_{\sigma, 0}} \, .
\end{equation}
In the quantum theory a classical radiation field is a coherent state, and \eqref{eqn:clCoherent} is the eigenvalue of the oscillator on it. In such a state the amplitude to emit one photon is this eigenvalue times the amplitude to emit none.

This is the soft theorem of \cite{Feleppa:2026inb}, which reads $\mathcal{M}_{b^{(\sigma)}} = - \mathcal{N}_{\ell m}/\sqrt{2\,\omega\,\ell\left(\ell+1\right)}$. On states localised on the sphere $\mathcal{N}_{\ell m}$ is $\Delta\mathcal{Q}_{\ell m}$ times the hard amplitude, so that \eqref{eqn:clCoherent} is the same statement per unit hard amplitude. The sign, the independence of the branch $\sigma$ and the power of the frequency all agree. The phase is absent there because the origin of $u$ and $v$ was placed at the process.

\section{Reflection and late times}\label{sec:clLateTimes}

\begin{figure}[h!]
\centering
\begin{tikzpicture}[x=0.6cm, y=0.6cm, >=stealth, font=\small]
  \def\rs{-7.5}
  \begin{scope}
    \clip (\rs,-2.6) rectangle (1.4,12.4);
    \fill[black!12] (0,-2.6) rectangle (1.4,12.4);
    \fill[black!7] (-4,0) -- (0,4) -- (-9,13) -- (-9,5) -- cycle;
    \fill[black!18] (-1.2,2.8) -- (0,4) -- (-9,13) -- (-9,10.6) -- cycle;
    \draw[dashed] (-4,0) -- (0,4) -- (-9,13);
    \draw[dashed] (-1.2,2.8) -- (-9,10.6);
    \draw[densely dotted, thick] (-2.1,1.9) -- (-1.2,2.8) -- (-2.1,3.7);
    \draw[thick, postaction={decorate, decoration={markings, mark=at position 0.5 with {\arrow{>}}}}] (-6.6,-2.6) -- (-4,0);
    \draw[thick, postaction={decorate, decoration={markings, mark=at position 0.5 with {\arrow{>}}}}] (-1.4,-2.6) -- (-4,0);
    \draw[thick, postaction={decorate, decoration={markings, mark=at position 0.45 with {\arrow{>}}}}] (-4,0) -- (\rs,3.5);
    \draw[thick, postaction={decorate, decoration={markings, mark=at position 0.08 with {\arrow{>}}, mark=at position 0.7 with {\arrow{>}}}}]
      plot[domain=0:9.2, samples=140, variable=\t] ({-2.170 - 1.4*ln(cosh((\t - 2.8)/1.4))}, {\t});
  \end{scope}
  \draw[very thick, ->] (\rs,-2.6) -- (\rs,13) node[above] {$t$};
  \foreach \y in {3.5,9.1,11.5} \draw[very thick] (\rs-0.18,\y) -- (\rs+0.18,\y);
  \node[left] at (\rs-0.1,0.4) {$0$};
  \node[left] at (\rs-0.1,6.3) {$-\tfrac{1}{2}\Delta\mathcal{Q}_{\ell m}$};
  \node[left] at (\rs-0.1,10.3) {$-\tfrac{1}{2}\Delta\mathcal{Q}_{\ell m} + q_n Y_{\ell m}\left(\Omega_n\right)$};
  \node[left] at (\rs-0.1,12.1) {$0$};
  \filldraw[fill=white, thick] (-4,-0.38) -- (-3.62,0) -- (-4,0.38) -- (-4.38,0) -- cycle;
  \node[below] at (-4,-0.45) {$D$};
  \fill (-1.2,2.8) circle (1.6pt);
  \node[right] at (-1.15,2.75) {$x_n$};
  \node[rotate=45, anchor=north, inner sep=6pt] at (-2.3,1.7) {$u = u_0$};
  \node[rotate=-45, below] at (-5.9,1.9) {$v = v_0$};
  \node[rotate=-45, above] at (-4.4,6.0) {$v = v_n$};
  \node[rotate=-45, above] at (-2.6,6.6) {$v = v_1$};
  \node[rotate=90] at (0.7,8.2) {$R\mu_\ell \gtrsim 1$};
  \node[right] at (-5.75,-1.75) {$\sigma = +1$};
  \node[right] at (-2.25,-1.75) {$\sigma = -1$};
  \draw[->] (\rs,-2.6) -- (2.0,-2.6) node[right] {$r^*$};
\end{tikzpicture}
\caption{A scattering process in the $\left(r^*, t\right)$ plane; the horizon is to the left. Two charges enter the region $D$, one on each radial branch, and two leave it. The leg that leaves on the ingoing branch falls in along $v = v_0$. The leg that leaves on the outgoing branch turns back and returns along $v = v_n$; the dotted lines are its null asymptotes, which meet at $x_n$. The dashed lines are the fronts of the radiated field. The outgoing front $u = u_0$ is reflected where $R\mu_\ell$ becomes of order one and returns along $v = v_1$. The shading marks where the radial electric flux is nonzero. The vertical axis is a surface of constant $r^*$, and the values beside it are those of \eqref{eqn:clTimeline}.}
\label{fig:clDiagram}
\end{figure}
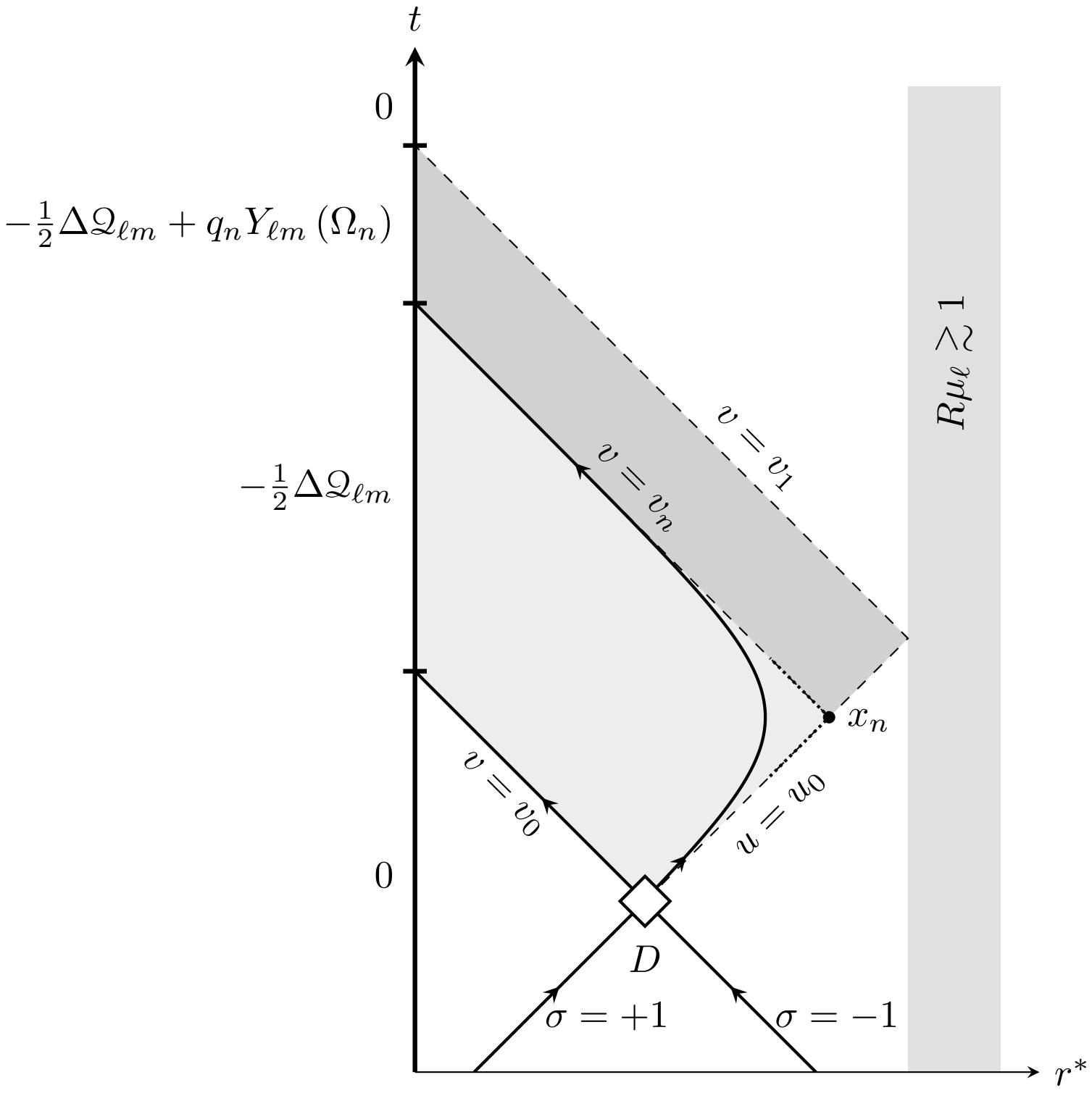

The results of \secref{sec:clRadiated} used the massless form \eqref{eqn:clGretPlateau} of the Green function. We now ask what the potential does to the radiated field, and what happens to a leg that moves outward. We first follow the outgoing front of the radiated field until it has been reflected. We then show that a leg that moves outward and turns back radiates as if it had reversed its direction at a point. Finally we put the two together and give the radial electric flux on a surface near the horizon at all times. The outcome is shown in \figref{fig:clDiagram}.

\subsection{The reflection of the radiated field}\label{sec:clReflectionSection}

The field of the process is $\mathcal{E}_{\ell m} = \Delta\mathcal{Q}_{\ell m}\,G_{\text{ret}}\left(x ; x_0\right)$ by \eqref{eqn:clRetardedField}, which also holds for the full Green function wherever \eqref{eqn:clGretExact} varies little over the region $D$. We look at it first in time and then in frequency.

\paragraph{In time.} For points at which the potential is negligible we insert \eqref{eqn:clGretWithReturn}, with the source at $x_0$,
\begin{equation}\label{eqn:clFieldWithReturn}
    \mathcal{E}_{\ell m}\left(x\right) ~ = ~ - \, \dfrac{1}{2}\,\Delta\mathcal{Q}_{\ell m}\,\theta\left(u - u_0\right)\Big[ \theta\left(v - v_0\right) - \theta\left(v - v_1\right)\Big] \, ,
\end{equation}
where $v_1 = u_0 - 2R\,\ln\!\big(e^{2\gamma}\ell\left(\ell+1\right)\big)$ by \eqref{eqn:clReturnRay}. On a surface of constant $r^*$ the flux takes the value $-\Delta\mathcal{Q}_{\ell m}/2$ when the ingoing front $v = v_0$ arrives, and returns to zero when the reflected front $v = v_1$ arrives. At fixed $r^*$ the time between the two arrivals is $v_1 - v_0$. The process is at the event $x_0 = \left(t_0, r^*_0\right)$, so that $u_0 = t_0 - r^*_0$ and $v_0 = t_0 + r^*_0$, and therefore $u_0 - v_0 = - 2r^*_0$. Near the horizon $r^*_0$ is negative, and
\begin{equation}\label{eqn:clReturnTime}
    v_1 - v_0 ~ = ~ 2\left|r^*_0\right| - 2R\,\ln\!\big(e^{2\gamma}\ell\left(\ell+1\right)\big) \, .
\end{equation}
The mirror of \secref{sec:clFrequency} is at $r^* = - R\ln\!\big(e^{2\gamma}\ell\left(\ell+1\right)\big)$. This is at a distance $\left|r^*_0\right| - R\ln\!\big(e^{2\gamma}\ell\left(\ell+1\right)\big)$ from the process. The time \eqref{eqn:clReturnTime} is twice this distance: the outgoing front travels from the process to the mirror and back.

\paragraph{In frequency.} Within the near-horizon potential the field is also known exactly. We define its transform in time by
\begin{equation}\label{eqn:clFieldTransform}
    \widetilde{\mathcal{E}}_{\ell m}\left(\omega, r^*\right) ~ \coloneqq ~ \int \mathrm{d}t \, e^{i\omega t}\,\mathcal{E}_{\ell m}\left(t, r^*\right) \, .
\end{equation}
The transform \eqref{eqn:clFourier} of the Green function and its exact form \eqref{eqn:clGfreq} give
\begin{align}\label{eqn:clExactFrequency}
    \widetilde{\mathcal{E}}_{\ell m}\left(\omega, r^*\right) ~ &= ~ \Delta\mathcal{Q}_{\ell m}\,e^{i\omega t_0}\,\widetilde{G}\left(\omega ; r^*, r^*_0\right) \nonumber \\
    &= ~ - \, 2R \, \Delta\mathcal{Q}_{\ell m}\, e^{i\omega t_0}\, I_{-2i\omega R}\left(\xi_<\right) K_{2i\omega R}\left(\xi_>\right) \, ,
\end{align}
with $\xi_<$ and $\xi_>$ the smaller and larger of $\xi\left(r^*\right)$ and $\xi\left(r^*_0\right)$. For points at which the potential is negligible we use \eqref{eqn:clGfreqNH} instead. At a radius inside the process, $r^* < r^*_0$, we have $\left|r^* - r^*_0\right| = r^*_0 - r^*$. Multiplying by $- i\omega$, which gives the transform of $\partial_t\mathcal{E}_{\ell m}$, and using $t_0 + r^*_0 = v_0$ and $t_0 - r^*_0 = u_0$,
\begin{equation}\label{eqn:clIngoingWithReturn}
    - i\omega\,\widetilde{\mathcal{E}}_{\ell m}\left(\omega, r^*\right) ~ = ~ - \, \dfrac{1}{2}\,\Delta\mathcal{Q}_{\ell m}\,\Big[ e^{i\omega v_0} + \mathcal{R}\left(\omega\right) e^{i\omega u_0} \Big]\, e^{-i\omega r^*} \, ,
\end{equation}
up to corrections of relative order $R^2\mu^2_\ell$. The first term is the ingoing front of \eqref{eqn:clPlateau}, and it is the ingoing branch of the soft theorem \eqref{eqn:clSoftTheorem}. The second term is the outgoing front after its reflection. At a radius outside the process the same steps give $- \tfrac{1}{2}\,\Delta\mathcal{Q}_{\ell m}\,e^{i\omega u_0}\big[ e^{i\omega r^*} + \mathcal{R}\left(\omega\right) e^{-i\omega r^*}\big]$, which is the outgoing front followed by its reflection.

\paragraph{The window of frequencies.} The second term of \eqref{eqn:clIngoingWithReturn} is a pulse of the opposite sign that arrives a time $v_1 - v_0$ after the first. With \eqref{eqn:clReflection}, $\mathcal{R}\left(\omega\right) e^{i\omega u_0} = - e^{i\omega v_1}$, and the bracket is
\begin{equation}\label{eqn:clTwoPulses}
    e^{i\omega v_0} - e^{i\omega v_1} ~ = ~ e^{i\omega v_0}\,\Big[ 1 - e^{i\omega\left(v_1 - v_0\right)} \Big] \, .
\end{equation}
For $\omega\left(v_1 - v_0\right) \gg 1$ the two pulses are separated by many periods. A wave packet of this frequency that is shorter than $v_1 - v_0$ has passed before the second pulse arrives, and only the first term contributes. At frequencies that are not small compared with $1/R$ the reflected pulse is not sharp, but $\left|\mathcal{R}\right| = 1$ and it still arrives later. By \eqref{eqn:clReturnTime} the condition $\omega\left(v_1 - v_0\right) \gg 1$ is $\omega \gg 1/2\left|r^*_0\right|$, for a process deep enough that $\left|r^*_0\right|$ is large compared with $R\ln\!\big(e^{2\gamma}\ell\left(\ell+1\right)\big)$. Together with the condition $\omega L \ll 1$ of \secref{sec:clSoftTheoremSection}, and with $L$ of order $1/E_p$, the soft theorem \eqref{eqn:clSoftTheorem} with its two branches therefore holds for
\begin{equation}\label{eqn:clWindow}
    \dfrac{1}{2\left|r^*_0\right|} ~ \ll ~ \omega ~ \ll ~ E_p \, .
\end{equation}
Below the lower end, $\omega\left(v_1 - v_0\right) \ll 1$, the two pulses arrive within one period and cancel. The bracket \eqref{eqn:clTwoPulses} is then $- i\omega\left(v_1 - v_0\right)$ to leading order, and the transform of $\partial_t\mathcal{E}_{\ell m}$ vanishes linearly in $\omega$. At zero frequency this transform is the total change of the flux, so the radial electric flux at a fixed radius returns to its initial value.

The value of \eqref{eqn:clExactFrequency} at $\omega = 0$ is the time integral of the flux at fixed $r^*$, and it is finite. At a radius inside the process at which the potential is negligible, where $I_0\left(\xi\right) \simeq 1$ and $K_0\left(\xi\right) \simeq - \ln\left(\xi/2\right) - \gamma$, it is $- \tfrac{1}{2}\,\Delta\mathcal{Q}_{\ell m}\left(v_1 - v_0\right)$. This is the constant value of the flux in \eqref{eqn:clFieldWithReturn} multiplied by the time \eqref{eqn:clReturnTime} for which it lasts. The exact result in frequency space and the picture in time agree.

The reflection coefficient in \eqref{eqn:clIngoingWithReturn} assumes that the wave turns back where the potential is exponential. It does not apply to frequencies above the peak of the Schwarzschild barrier, for which the outgoing front escapes.

\subsection{Legs that turn back}\label{sec:clTurningSection}

The outgoing front is not the only thing that returns. A leg that moves outward does not remain null, because its mass \eqref{eqn:scalarMass} grows as $e^{r^*/R}$. Its velocity decreases and vanishes at the turning point, at the radius $r^*_{\text{tp}}$ at which $m^2_{\ell_n}\left(r^*_{\text{tp}}\right) = E^2_n$. By \eqref{eqn:clKinematics} its acceleration there is directed inward, so the leg turns back.\footnote{We consider legs for which $f = E^2_n/\left(L^2_n/R^2 + m^2\right) \ll 1$ at the turning point. This is the condition that the turning point lie in the near-horizon region. Since $E_n$ is the Killing energy, this is compatible with the leg being null at the process, which requires only $E^2_n \gg m^2_{\ell_n}\left(r^*_0\right)$. A leg of higher energy turns back further out, or escapes, and is not described by what follows.} During the turn the source \eqref{eqn:clCurlPointCharge} is not small, and we now compute what it radiates.

Where the potential is exponential we may write $m^2_{\ell_n}\left(r^*\right) = E^2_n\,e^{\left(r^* - r^*_{\text{tp}}\right)/R}$, and the first equation of \eqref{eqn:clKinematics} becomes $\dot{X}^2_n = 1 - e^{\left(X_n - r^*_{\text{tp}}\right)/R}$. Its solution that turns at the time $t_{\text{tp}}$ is
\begin{equation}\label{eqn:clTurningLeg}
    X_n\left(t\right) ~ = ~ r^*_{\text{tp}} - 2R\,\ln\cosh\left(\dfrac{t - t_{\text{tp}}}{2R}\right) \, , \qquad \dot{X}_n ~ = ~ - \tanh\left(\dfrac{t - t_{\text{tp}}}{2R}\right) \, .
\end{equation}
The velocity changes from $+1$ to $-1$ while $\left|t - t_{\text{tp}}\right|$ is of order $R$, so the turn takes a time of order $R$. Long before and long after it, $\cosh s \simeq \tfrac{1}{2}\,e^{\left|s\right|}$ with $s = \left(t - t_{\text{tp}}\right)/2R$, and \eqref{eqn:clTurningLeg} becomes
\begin{equation}
    X_n\left(t\right) ~ \simeq ~ r^*_{\text{tp}} - \left|t - t_{\text{tp}}\right| + 2R\ln 2 \, .
\end{equation}
Before the turn $\left|t - t_{\text{tp}}\right| = t_{\text{tp}} - t$, and $t - X_n$ is the constant $t_{\text{tp}} - r^*_{\text{tp}} - 2R\ln 2$. On the worldline $t - X_n$ is the value of $u$, so the leg is on an outgoing ray $u = u_n$. After the turn $\left|t - t_{\text{tp}}\right| = t - t_{\text{tp}}$, and $t + X_n$, the value of $v$, is the constant $t_{\text{tp}} + r^*_{\text{tp}} + 2R\ln 2$. The leg is then on an ingoing ray $v = v_n$. The two rays are
\begin{equation}\label{eqn:clAsymptotes}
    u_n ~ = ~ t_{\text{tp}} - r^*_{\text{tp}} - 2R\ln 2 \, , \qquad v_n ~ = ~ t_{\text{tp}} + r^*_{\text{tp}} + 2R\ln 2 \, .
\end{equation}
The two rays meet at the event $x_n = \left(t_{\text{tp}}, r^*_{\text{tp}} + 2R\ln 2\right)$, at a radius larger than that of the turning point by $2R \ln 2$.

In \secref{sec:clOutFieldSection} the source was a point. For a general source \eqref{eqn:clInOut} gives $\mathcal{E}^{\text{out}}_{\ell m} - \mathcal{E}^{\text{in}}_{\ell m}$ as the integral of $G_{\text{ret}} - G_{\text{adv}}$ against $S_{\ell m}$, and in the massless form $G_{\text{ret}}\left(x ; x'\right) - G_{\text{adv}}\left(x ; x'\right) = - \tfrac{1}{4}\big[\mathrm{sgn}\left(u - u'\right) + \mathrm{sgn}\left(v - v'\right)\big]$, as in \eqref{eqn:clOutField}. Taking the derivative of each branch along its null coordinate and transforming as in \eqref{eqn:clSoftTheorem},
\begin{equation}\label{eqn:clBranchTransform}
    \int \mathrm{d}w_\sigma \, e^{i\omega w_\sigma}\,\partial_{w_\sigma}\mathcal{E}^{(\sigma)}_{\ell m} ~ = ~ - \, \dfrac{1}{2}\int \mathrm{d}t \, \mathrm{d}r^* \, e^{i\omega w_\sigma}\,S_{\ell m} \, .
\end{equation}
The radiated field on a branch depends on the source only through its transform along the null coordinate of that branch. For the point source $\Delta\mathcal{Q}_{\ell m}\,\delta^2\left(x - x_0\right)$ this is \eqref{eqn:clSoftTheorem}.

We now compute the right-hand side of \eqref{eqn:clBranchTransform} for the source \eqref{eqn:clCurlPointCharge} of a single charge on an arbitrary worldline. Take the outgoing branch, $e^{i\omega u} = e^{i\omega\left(t - r^*\right)}$. The integral over $r^*$ is done with the delta functions, using $\int \mathrm{d}r^* \, e^{-i\omega r^*}\delta'\left(r^* - X_n\right) = i\omega\,e^{-i\omega X_n}$, and leaves
\begin{equation}\label{eqn:clLegIntegrand}
    \int \mathrm{d}t \, \mathrm{d}r^* \, e^{i\omega u}\,S_{\ell m} ~ = ~ - \, \kappa_n \int \mathrm{d}t \, \Big[ \ddot{X}_n + i\omega\left(1 - \dot{X}^2_n\right)\Big]\,e^{i\omega\left(t - X_n\right)} \, .
\end{equation}
The integrand is a total derivative, since $\tfrac{\mathrm{d}}{\mathrm{d}t}\,e^{i\omega\left(t - X_n\right)} = i\omega\big(1 - \dot{X}_n\big)e^{i\omega\left(t - X_n\right)}$ and $\big(1 + \dot{X}_n\big)\big(1 - \dot{X}_n\big) = 1 - \dot{X}^2_n$. The ingoing branch is treated in the same way, and
\begin{subequations}\label{eqn:clLegIdentity}
\begin{align}
    \int \mathrm{d}t \, \mathrm{d}r^* \, e^{i\omega u}\,S_{\ell m} ~ &= ~ - \, \kappa_n \int \mathrm{d}t \, \dfrac{\mathrm{d}}{\mathrm{d}t}\Big[ \big(1 + \dot{X}_n\big)\,e^{i\omega\left(t - X_n\right)} \Big] \, , \label{eqn:clLegIdentityEarly} \\
    \int \mathrm{d}t \, \mathrm{d}r^* \, e^{i\omega v}\,S_{\ell m} ~ &= ~ \kappa_n \int \mathrm{d}t \, \dfrac{\mathrm{d}}{\mathrm{d}t}\Big[ \big(1 - \dot{X}_n\big)\,e^{i\omega\left(t + X_n\right)} \Big] \, . \label{eqn:clLegIdentityLate}
\end{align}
\end{subequations}
Only the endpoints of the worldline contribute. This holds for any motion of the charge and at every frequency.

For \eqref{eqn:clTurningLeg} the endpoints are the two null asymptotes. At early times $\dot{X}_n \rightarrow 1$ and $t - X_n \rightarrow u_n$. At late times $\dot{X}_n \rightarrow -1$ and $t + X_n \rightarrow v_n$. In \eqref{eqn:clLegIdentityEarly} the bracket therefore vanishes at late times and is $2\,e^{i\omega u_n}$ at early times. In \eqref{eqn:clLegIdentityLate} it is $2\,e^{i\omega v_n}$ at late times and vanishes at early times. With \eqref{eqn:clKappa},
\begin{subequations}\label{eqn:clTurnTransforms}
\begin{align}
    \int \mathrm{d}t \, \mathrm{d}r^* \, e^{i\omega u}\,S_{\ell m} ~ &= ~ - \, 2\,q_n Y_{\ell m}\left(\Omega_n\right) e^{i\omega u_n} \, , \label{eqn:clTurnTransformsEarly} \\ 
    \int \mathrm{d}t \, \mathrm{d}r^* \, e^{i\omega v}\,S_{\ell m} ~ &= ~ - \, 2\,q_n Y_{\ell m}\left(\Omega_n\right) e^{i\omega v_n} \, . \label{eqn:clTurnTransformsLate}
\end{align}
\end{subequations}
These are the transforms of the point source $- 2\,q_n Y_{\ell m}\left(\Omega_n\right)\delta^2\left(x - x_n\right)$ at the event $x_n$ at which the two asymptotes meet. By \eqref{eqn:clBranchTransform}, a leg that turns back radiates exactly as a leg that reverses its radial direction at $x_n$. For such a reversal $\sigma_n$ changes from $+1$ to $-1$, and \eqref{eqn:clVertexSource} gives the same strength, $\Delta\mathcal{Q}_{\ell m} = - 2\,q_n Y_{\ell m}\left(\Omega_n\right)$.

The smoothness of the turn does not suppress the radiation. The massless Green function in two dimensions is constant inside the light cone, so the field depends only on the integrated source. This requires that the potential of the photon be negligible where the leg turns, $R^2\mu^2_\ell\left(r^*_{\text{tp}}\right) \ll 1$. This is stronger than the condition that the turning point lie in the near-horizon region. With $f = E^2_n/\left(L^2_n/R^2 + m^2\right)$ at the turning point, this reads $\ell\left(\ell+1\right)E^2_n R^2 \ll L^2_n + m^2R^2$. For a given leg it holds for the low partial waves of the field. 

A leg that turns where the potential of the photon is not negligible requires the full Green function \eqref{eqn:clGretExact}, and we do not compute its field. For a given leg this is the case for the high partial waves. It affects only late times. Such a leg returns after the reflected front, as we show in \eqref{eqn:clOrderOfReturns}. In terms of the mirror of \secref{sec:clFrequency} it turns behind the mirror, and its radiation does not reach the region inside it. The flux then returns to zero when the reflected front arrives, and the soft theorem and the window \eqref{eqn:clWindow} are unchanged.

\subsection{The flux at late times}\label{sec:clFluxLate}

We now combine the two results. Consider a surface of constant $r^*$ inside the process, and suppose that one outgoing leg turns back. Three fronts reach the surface.

The first is the ingoing front of the process, at $v = v_0$, after which the flux is $-\Delta\mathcal{Q}_{\ell m}/2$ by \eqref{eqn:clFieldWithReturn}. The second is the ingoing front of the turn. The turn acts as the point source $- 2\,q_n Y_{\ell m}\left(\Omega_n\right)\delta^2\left(x - x_n\right)$, and by \eqref{eqn:clGretPlateau} it adds $q_n Y_{\ell m}\left(\Omega_n\right)$ to the flux for $v > v_n$. The leg left the process along the outgoing front, so $u_n = u_0$, and by \eqref{eqn:clAsymptotes}
\begin{equation}\label{eqn:clTurnArrival}
    v_n ~ = ~ u_0 + 2r^*_{\text{tp}} + 4R\ln 2 \, .
\end{equation}
The third is the reflected front at $v = v_1$. By \eqref{eqn:clGretWithReturn} the ray on which a reflected front returns depends only on the outgoing ray of its source. The process and the turn lie on the same outgoing ray $u_0$, so the fields of both are cancelled at $v_1$.

It remains to order the last two arrivals. Subtracting $v_1$ from \eqref{eqn:clTurnArrival}, and collecting the terms into a single logarithm with $R\mu_\ell\left(r^*_{\text{tp}}\right) = \sqrt{\ell\left(\ell+1\right)}\,e^{r^*_{\text{tp}}/2R}$,
\begin{equation}\label{eqn:clOrderOfReturns}
    v_n - v_1 ~ = ~ 4R\,\ln\!\big(2\,e^{\gamma} R\,\mu_\ell\left(r^*_{\text{tp}}\right)\big) \, .
\end{equation}
This is negative when $R^2\mu^2_\ell\left(r^*_{\text{tp}}\right) \ll 1$, which was the condition of \secref{sec:clTurningSection}. The leg returns before the reflected wave. With no incoming radiation the radial electric flux on the surface is therefore
\begin{equation}\label{eqn:clTimeline}
    \mathcal{E}_{\ell m} ~ = ~
    \begin{cases}
    0 \, , & v < v_0 \, , \\[0.2em]
    - \tfrac{1}{2}\,\Delta\mathcal{Q}_{\ell m} \, , & v_0 < v < v_n \, , \\[0.2em]
    - \tfrac{1}{2}\,\Delta\mathcal{Q}_{\ell m} + q_n Y_{\ell m}\left(\Omega_n\right) \, , & v_n < v < v_1 \, , \\[0.2em]
    0 \, , & v > v_1 \, .
    \end{cases}
\end{equation}
In the third interval the flux is that of a process whose outgoing leg was on the ingoing branch from the start. In the opposite case the leg returns after the reflected wave, and the third interval of \eqref{eqn:clTimeline} is absent. If several legs turn back, each adds its own step at its own $v_n$. The soft theorem \eqref{eqn:clSoftTheorem} with the charges of the original legs then requires frequencies large compared with the inverse of $v_n - v_0$ for the earliest such leg, which tightens the lower end of \eqref{eqn:clWindow}.

One qualification concerns the incoming legs. An incoming leg on the ingoing branch has the same history in reverse. It reached the process from larger radius, where it was not null, and it may itself have turned back. The field it radiated belongs to the in-field. It does not enter \eqref{eqn:clOutField}, and \eqref{eqn:clTimeline} is the field of the process and of the later history of its outgoing legs alone.

\section{Corrections}\label{sec:clCorrections}

The soft theorem \eqref{eqn:clSoftTheorem} was derived with three simplifications. The legs were taken to be null outside the process, their angles were held fixed, and the process was treated as a point. Inside $D$ no assumption was made about the charges. The integral of the source over $D$ is fixed by the legs that cross its boundary, by \eqref{eqn:clStokes}, and the interior enters only through the size of $D$. The massless form of the Green function was a fourth simplification. Its corrections are the reflection of \secref{sec:clLateTimes}. In this section we compute the correction to each of the first three simplifications in turn. We then discuss logarithms of the frequency, which appear at subleading order in flat space.

\subsection{The masses of the legs}\label{sec:clLegMasses}

A leg is null only up to terms of order $m^2_{\ell_n}/E^2_n$, and to that order it sources the radial electric flux along its whole length. This part of the source lies outside $D$, and it was dropped in \secref{sec:clProcess}. Inserting \eqref{eqn:clKinematics} and \eqref{eqn:clKappa} into \eqref{eqn:clCurlPointCharge}, the source of a leg is
\begin{equation}\label{eqn:clLegSource}
    S_{\ell m} ~ = ~ \dfrac{q_n Y_{\ell m}\left(\Omega_n\right)}{E^2_n}\Big[ - \dfrac{1}{2}\,\dfrac{\mathrm{d}m^2_{\ell_n}}{\mathrm{d}r^*}\left(X_n\right)\delta\left(r^* - X_n\right) + m^2_{\ell_n}\left(X_n\right)\delta'\left(r^* - X_n\right) \Big] \, .
\end{equation}
We compute the field it produces for a leg that leaves $D$, on either branch, at a field point $x = \left(t, r^*\right)$ that has all of $D$ in its past light cone, $u > u_0 + L$ and $v > v_0 + L$. We use the massless Green function \eqref{eqn:clGretPlateau}, which is $-1/2$ inside the past light cone of the field point and zero outside it. The field is therefore $-1/2$ times the integral of \eqref{eqn:clLegSource} over the part of the leg that lies in the past light cone $u' < u$, $v' < v$, and outside $D$.

\begin{figure}[h!]
\centering
\begin{tikzpicture}[x=0.6cm, y=0.6cm, >=stealth, font=\small]
  \begin{scope}
    \begin{scope}
      \clip (-6.3,-1.1) rectangle (4.9,6.5);
      \fill[black!6] (-1,6) -- (-8.1,-1.1) -- (6.1,-1.1) -- cycle;
      \draw[thick] (-8.1,-1.1) -- (-1,6) -- (6.1,-1.1);
      \draw[densely dotted, thick] (0,0.8) -- (-3.1,3.9);
      \draw[very thick, postaction={decorate, decoration={markings, mark=at position 0.22 with {\arrow{>}}, mark=at position 0.9 with {\arrow{>}}}}]
        plot[smooth] coordinates {(0.5,0.3) (1.55,1.5) (2.5,2.5) (3.2,3.4) (3.6,4.1)};
    \end{scope}
    \filldraw[fill=black!22, thick] (0,-0.8) -- (0.8,0) -- (0,0.8) -- (-0.8,0) -- cycle;
    \node at (0,0) {$D$};
    \draw[dashed] (-5.5,1.5) -- (-0.7,1.5);
    \draw[line width=1.8pt] (-0.7,1.5) -- (3.5,1.5);
    \foreach \p in {(-5.5,1.5),(-0.7,1.5),(1.55,1.5),(3.5,1.5)} \fill \p circle (1.8pt);
    \node[above] at (-4.3,1.5) {$a\left(t'\right)$};
    \node[below left] at (-0.7,1.5) {$d\left(t'\right)$};
    \node[below right] at (1.5,1.45) {$X_n\left(t'\right)$};
    \node[right] at (3.6,1.5) {$b\left(t'\right)$};
    \fill (0.5,0.3) circle (1.8pt);
    \node[right] at (0.75,0.2) {$t_i$};
    \fill (2.5,2.5) circle (1.8pt);
    \node[right] at (2.65,2.45) {$t_c$};
    \fill (-1,6) circle (1.8pt);
    \node[above] at (-1,6.05) {$x$};
    \node[rotate=45, above] at (-3.9,3.1) {$u' = u$};
    \node[rotate=-45, above] at (0.9,4.1) {$v' = v$};
    \node[rotate=-45, above] at (-2.0,2.8) {$v' = v_0 + L$};
    \draw[->] (-6.1,4.9) -- (-5.2,4.9) node[right] {$r^{*\prime}$};
    \draw[->] (-6.1,4.9) -- (-6.1,5.8) node[above] {$t'$};
    \node at (-0.7,-1.9) {(a)};
  \end{scope}
  \begin{scope}[xshift=7.4cm]
    \begin{scope}
      \clip (-3.4,-1.1) rectangle (4.9,6.5);
      \fill[black!6] (-1,6) -- (-8.1,-1.1) -- (6.1,-1.1) -- cycle;
      \draw[thick] (-8.1,-1.1) -- (-1,6) -- (6.1,-1.1);
      \draw[densely dotted, thick] (0,0.8) -- (-3.1,3.9);
      \draw[very thick, postaction={decorate, decoration={markings, mark=at position 0.14 with {\arrow{>}}, mark=at position 0.62 with {\arrow{>}}}}]
        plot[domain=0.3:6.05, samples=140, variable=\t] ({1.784 - 0.6*ln(cosh((\t - 2.0)/0.6))}, {\t});
    \end{scope}
    \filldraw[fill=black!22, thick] (0,-0.8) -- (0.8,0) -- (0,0.8) -- (-0.8,0) -- cycle;
    \node at (0,0) {$D$};
    \fill (0.5,0.3) circle (1.8pt);
    \node[right] at (0.75,0.2) {$t_i$};
    \fill (-1.4,5.6) circle (1.8pt);
    \node[left] at (-1.55,5.65) {$t_c$};
    \fill (-1,6) circle (1.8pt);
    \node[above] at (-1,6.05) {$x$};
    \node[rotate=45, above] at (-2.7,4.3) {$u' = u$};
    \node[rotate=-45, above] at (2.4,2.6) {$v' = v$};
    \node at (0.75,-1.9) {(b)};
  \end{scope}
\end{tikzpicture}
\caption{The integral of the source of a leg on the branch $\sigma_n = +1$ over the past light cone of the field point $x$, which is shaded. Its edges are $u' = u$, at the radius $a\left(t'\right)$, and $v' = v$, at the radius $b\left(t'\right)$. The leg leaves $D$ at the time $t_i$ and leaves the light cone at the time $t_c$. (a) A leg that is at a larger radius than the field point at the time $t$ leaves through the edge $v' = v$. At a time $t'$ between $t_i$ and $t_c$ the radial integral runs over the thick segment, from $d\left(t'\right)$ on the dotted ray $v' = v_0 + L$, which continues the edge of $D$, to $b\left(t'\right)$. (b) A leg that has turned back and passed the radius of the field point leaves through the edge $u' = u$. The dotted ray ends on the edge $u' = u$ below the point at which the leg leaves, so that the lower end of the radial integral is $a\left(t'\right)$ there.}
\label{fig:clLegCone}
\end{figure}
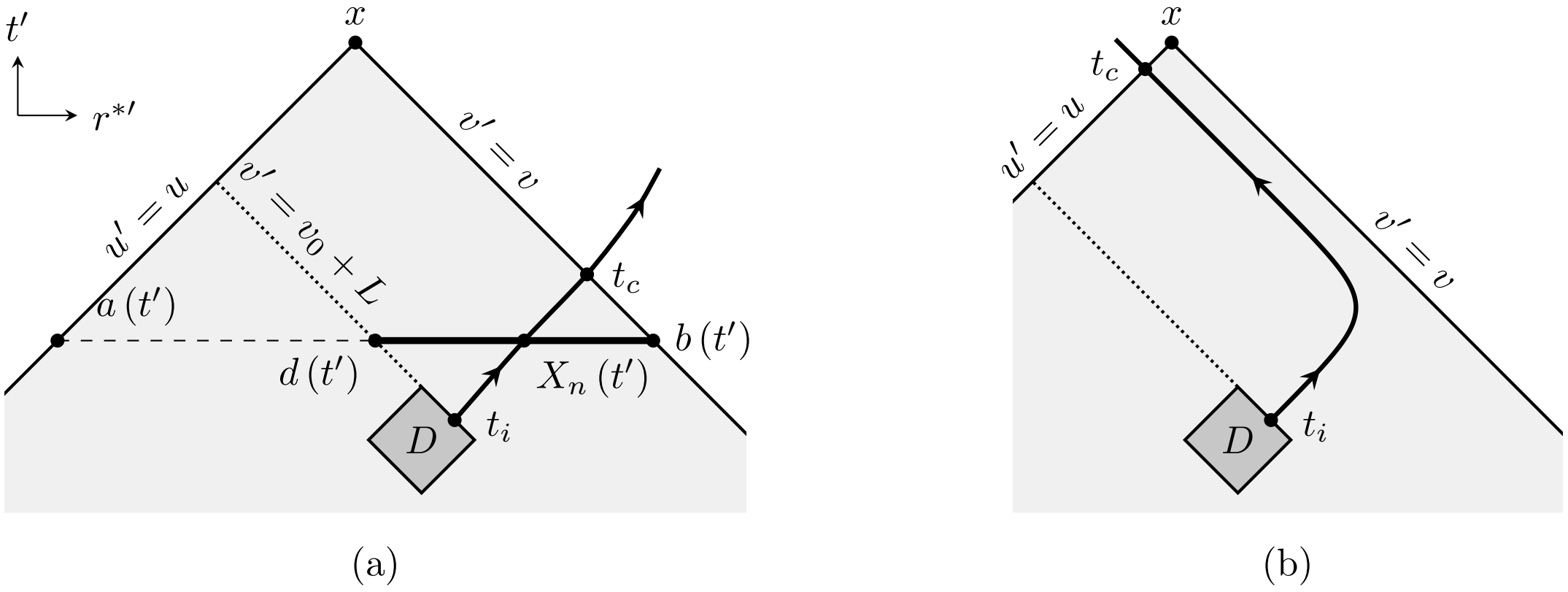

\paragraph{The region of integration.} At fixed $t' < t$ the light cone is the interval $a\left(t'\right) < r^{*\prime} < b\left(t'\right)$, with $a\left(t'\right) \coloneqq r^{*} - \left(t-t'\right)$ and $b\left(t'\right) \coloneqq r^{*} + \left(t - t'\right)$. Consider first a leg on the branch $\sigma_n = +1$. It leaves $D$ at a time $t_i$ through the edge $v' = v_0 + L$, which at the time $t'$ is at the radius $d\left(t'\right) \coloneqq v_0 + L - t'$. Along any worldline $v'$ does not decrease, so at all later times the leg is at $r^{*\prime} > d\left(t'\right)$. All of $D$ is at $r^{*\prime} < d\left(t'\right)$. Restricting the radial integral to $r^{*\prime} > d\left(t'\right)$ therefore removes $D$ and no part of the leg. The lower end of the radial integral is then the larger of $a\left(t'\right)$ and $d\left(t'\right)$, which we call $c\left(t'\right)$. At early times it is $d\left(t'\right)$. The light cone, the region $D$ and the leg are drawn in \figref{fig:clLegCone}. 

The dotted ray in \figref{fig:clLegCone} moves inward and meets the edge $u' = u$ at the time $t' = \left(u + v_0 + L\right)/2$, where it ends in the figure. At later times the lower end is $a\left(t'\right)$. The change in the field is
\begin{equation}
    \delta\mathcal{E}_{\ell m}\left(x\right) ~ = ~ - \, \dfrac{1}{2} \int_{t' < t} \mathrm{d}t' \int_{c\left(t'\right)}^{b\left(t'\right)} \mathrm{d}r^{*\prime} \, S_{\ell m}\left(t' \, , \, r^{*\prime}\right) \, .
\end{equation}
Inserting the source \eqref{eqn:clLegSource}, with $X_n = X_n\left(t'\right)$, and integrating over the radial coordinate, we find
\begin{align}\label{eqn:clLegRadial}
    \delta\mathcal{E}_{\ell m}\left(x\right) = \dfrac{q_n Y_{\ell m}\left(\Omega_n\right)}{4 E^2_n}\int_{t' < t} \mathrm{d}t' \, \Bigg[ & \dfrac{\mathrm{d}m^2_{\ell_n}}{\mathrm{d}r^{*}}\left(X_n\right)\Big( \theta\left(b\left(t'\right) - X_n\right) - \theta\left(c\left(t'\right) - X_n\right) \Big) \nonumber \\
    & - 2\, m^2_{\ell_n}\left(X_n\right)\Big( \delta\left(b\left(t'\right) - X_n\right) - \delta\left(c\left(t'\right) - X_n\right) \Big) \Bigg] .
\end{align}
The first line is an integral over the times at which the leg is inside the interval. The second line contributes only at the times at which the leg is at one of its ends.

Now, to perform the integral over time, we need to know where the three functions $d - X_n$, $b - X_n$ and $a - X_n$ change sign. Their derivatives with respect to $t'$ are
\begin{equation}\label{eqn:clEdgeDerivatives}
    \dfrac{\mathrm{d}}{\mathrm{d}t'}\left(d - X_n\right) ~ = ~ \dfrac{\mathrm{d}}{\mathrm{d}t'}\left(b - X_n\right) ~ = ~ - \big(1 + \dot{X}_n\big) \, , \qquad \dfrac{\mathrm{d}}{\mathrm{d}t'}\left(a - X_n\right) ~ = ~ 1 - \dot{X}_n \, .
\end{equation}
Since $\big|\dot{X}_n\big| < 1$, the first two functions decrease and the third increases. Each therefore has at most one zero.

The three functions are the horizontal distances in \figref{fig:clLegCone} from the leg to the dotted ray, to the edge $v' = v$ and to the edge $u' = u$. The first vanishes at $t_i$, where the leg is on the edge of $D$, and is negative afterwards. At $t_i$ the leg is inside the light cone, so $b - X_n > 0$ and $a - X_n < 0$. The leg leaves the light cone once, at a time $t_c$ with $t_i < t_c < t$. If it is at a larger radius than the field point at the time $t$, $X_n\left(t\right) > r^*$, it leaves through the edge $v' = v$, as in panel (a) of \figref{fig:clLegCone}. Then $b - X_n$ vanishes at $t_c$ and $a - X_n$ remains negative. If $X_n\left(t\right) < r^*$ it leaves through the edge $u' = u$, as in panel (b). Then $a - X_n$ vanishes at $t_c$ and $b - X_n$ remains positive.

We can now evaluate the two brackets of \eqref{eqn:clLegRadial}. Consider first the difference of step functions. Before $t_i$ we have $d - X_n > 0$, and therefore $c - X_n > 0$, while $b - X_n > 0$. Both step functions are one and their difference is zero. Between $t_i$ and $t_c$ both $a - X_n$ and $d - X_n$ are negative, so $c - X_n$ is negative, and $b - X_n$ is positive. The difference is one. After $t_c$ the leg is outside the light cone and the difference is zero again. If the leg has left through the edge $v' = v$, as in panel (a) of \figref{fig:clLegCone}, it is at a larger radius than both ends of the interval, and $b - X_n$ and $c - X_n$ are both negative. If it has left through the edge $u' = u$, as in panel (b), it is at a smaller radius than both ends, and $a - X_n$, and therefore $c - X_n$, is positive together with $b - X_n$. The first line of \eqref{eqn:clLegRadial} is therefore an integral from $t_i$ to $t_c$.

Consider next the delta functions. The function $c - X_n$ vanishes at $t_i$, where the leg is on the edge of $D$ and $c = d$. If the leg leaves the light cone through the edge $u' = u$, as in panel (b) of \figref{fig:clLegCone}, the function vanishes a second time, at $t_c$, where $c = a$. In terms of $d$ and $a$ we may therefore write $\delta\left(c - X_n\right) = \delta\left(d - X_n\right) + \delta\left(a - X_n\right)$. This also holds if the leg leaves through the edge $v' = v$, as in panel (a). In that case $a - X_n$ has no zero and $\delta\left(a - X_n\right)$ vanishes, while $\delta\left(b - X_n\right)$ contributes at $t_c$. If the leg leaves through $u' = u$, it is $b - X_n$ that has no zero, and $\delta\left(b - X_n\right)$ vanishes.

Finally, by \eqref{eqn:clKinematics}, $\mathrm{d}m^2_{\ell_n}/\mathrm{d}r^* = - 2E^2_n\,\ddot{X}_n$ and $m^2_{\ell_n} = E^2_n\big(1 - \dot{X}^2_n\big)$ on the worldline. With these, \eqref{eqn:clLegRadial} becomes
\begin{align}\label{eqn:clLegTime}
    \delta\mathcal{E}_{\ell m}\left(x\right) &= - \, \dfrac{q_n Y_{\ell m}\left(\Omega_n\right)}{2}\Bigg[ \int_{t_i}^{t_c} \mathrm{d}t' \, \ddot{X}_n \nonumber \\
    &\hspace{2.35cm} + \int \mathrm{d}t' \, \big(1 - \dot{X}^2_n\big)\Big( \delta\left(b - X_n\right) - \delta\left(a - X_n\right) - \delta\left(d - X_n\right) \Big) \Bigg] \, .
\end{align}
The first integral is $\dot{X}_c - \dot{X}_i$, where $\dot{X}_i$ and $\dot{X}_c$ are the velocities of the leg at $t_i$ and $t_c$. For the others we use that, for a function $h\left(t'\right)$ with a single zero at $t' = \bar{t}$,
\begin{equation}
    \int \mathrm{d}t' \, g\left(t'\right)\delta\left(h\left(t'\right)\right) ~ = ~ \dfrac{g\left(\bar{t}\right)}{\left|h'\left(\bar{t}\right)\right|} \, .
\end{equation}
Here $g = 1 - \dot{X}^2_n = \big(1 + \dot{X}_n\big)\big(1 - \dot{X}_n\big)$, and the derivatives of the three functions $h$ are given in \eqref{eqn:clEdgeDerivatives}. Their moduli are $1 + \dot{X}_n$ for $d - X_n$ and $b - X_n$, and $1 - \dot{X}_n$ for $a - X_n$. Therefore
\begin{align}\label{eqn:clLegDeltas}
    \int \mathrm{d}t' \, \big(1 - \dot{X}^2_n\big)\,\delta\left(d - X_n\right) &= ~ \dfrac{1 - \dot{X}^2_i}{1 + \dot{X}_i} ~ = ~ 1 - \dot{X}_i \, , \nonumber \\
    \int \mathrm{d}t' \, \big(1 - \dot{X}^2_n\big)\,\delta\left(b - X_n\right) &= ~ \dfrac{1 - \dot{X}^2_c}{1 + \dot{X}_c} ~ = ~ 1 - \dot{X}_c \quad \text{if the leg leaves through } v' = v \, , \nonumber \\
    \int \mathrm{d}t' \, \big(1 - \dot{X}^2_n\big)\,\delta\left(a - X_n\right) &= ~ \dfrac{1 - \dot{X}^2_c}{1 - \dot{X}_c} ~ = ~ 1 + \dot{X}_c \quad \text{if the leg leaves through } u' = u \, .
\end{align}
If the leg leaves through $v' = v$, the square bracket in \eqref{eqn:clLegTime} is $\big(\dot{X}_c - \dot{X}_i\big) + \big(1 - \dot{X}_c\big) - \big(1 - \dot{X}_i\big) = 0$. If it leaves through $u' = u$, the square bracket is $\big(\dot{X}_c - \dot{X}_i\big) - \big(1 + \dot{X}_c\big) - \big(1 - \dot{X}_i\big) = - 2$. The velocities cancel in both cases, and
\begin{equation}
    \delta\mathcal{E}_{\ell m}\left(x\right) ~ = ~ q_n Y_{\ell m}\left(\Omega_n\right)\,\theta\left(r^* - X_n\left(t\right)\right) \, , \qquad \sigma_n ~ = ~ + 1 \, .
\end{equation}
A leg on the branch $\sigma_n = -1$ leaves $D$ through the edge $u' = u_0 + L$, which is at the radius $t' - u_0 - L$, and remains at smaller radii. The upper limit of the radial integral is then the smaller of $b\left(t'\right)$ and this radius, and the lower limit is $a\left(t'\right)$. The same steps give zero if the leg leaves the light cone through $u' = u$, and $- q_n Y_{\ell m}\left(\Omega_n\right)$ if it leaves through $v' = v$. Putting both branches together,
\begin{equation}\label{eqn:clLegExact}
    \delta\mathcal{E}_{\ell m}\left(x\right) ~ = ~ \sigma_n\,q_n Y_{\ell m}\left(\Omega_n\right)\,\theta\Big(\sigma_n\big(r^* - X_n\left(t\right)\big)\Big) \, .
\end{equation}
No expansion in $m^2_{\ell_n}/E^2_n$ was made. The result holds for any worldline, as long as the massless Green function applies in the region of integration. It holds for field points that have all of $D$ in their past light cone. For a field point within a distance $L$ of the two fronts the region of integration cuts through $D$, and the field depends on the source inside it, as in \secref{sec:clRetarded}.

\paragraph{Incoming legs.} An incoming leg lies in the past of $D$, and does not cross the light cone of the field point. It is inside the light cone from the far past until it enters $D$ through a null edge. The same steps, with the integral over $t'$ ending at that edge, give
\begin{equation}\label{eqn:clIncomingLeg}
    \delta\mathcal{E}_{\ell m}\left(x\right) ~ = ~ - \, \dfrac{1}{2}\,\sigma_{n'}\,q_{n'} Y_{\ell m}\left(\Omega_{n'}\right)\Big[ 1 - \sigma_{n'}\,\dot{X}_{n'}\left(-\infty\right) \Big] \, ,
\end{equation}
where $\dot{X}_{n'}\left(-\infty\right)$ is the velocity of the leg in the far past. A leg on the branch $+1$ comes from the horizon, where it is null, and \eqref{eqn:clIncomingLeg} vanishes. A leg on the branch $-1$ comes from larger radius, and its contribution depends on its earlier history. It belongs to the in-field, as discussed at the end of \secref{sec:clFluxLate}.

\paragraph{The integral over $D$.} The line integral of \secref{sec:clProcess} is not changed by the masses either. On an edge of constant $v$ we have $\mathrm{d}r^* = - \mathrm{d}t$, and by \eqref{eqn:clReducedComponents} a leg of velocity $\dot{X}_n$ contributes $r^2 J^{\ell m}_a\,\mathrm{d}x^a = - \kappa_n\big(1 + \dot{X}_n\big)\,\delta\left(r^* - X_n\right)\mathrm{d}t$. Along the edge the argument of the delta function has the derivative $- \big(1 + \dot{X}_n\big)$ with respect to $t$, so the integral is $- \kappa_n$ if $t$ increases along the edge and $+ \kappa_n$ if it decreases, whatever the velocity. The same holds on an edge of constant $u$, with $1 - \dot{X}_n$ in place of $1 + \dot{X}_n$. The integral of the source over $D$ is therefore $\Delta\mathcal{Q}_{\ell m}$ without corrections.

\paragraph{The result.} The field at a point that has all of $D$ in its past light cone is the sum of three parts: $- \Delta\mathcal{Q}_{\ell m}/2$ from the region $D$, \eqref{eqn:clLegExact} for each outgoing leg, and \eqref{eqn:clIncomingLeg} for each incoming leg. The last vanishes for legs that come from the horizon, and we do not consider it further. For a null leg \eqref{eqn:clLegExact} vanishes. A null leg on the branch $+1$ is on a ray $u' = u_n$. It starts on the boundary of $D$, where $u' \leq u_0 + L$, and the field point has $u > u_0 + L$, so that $u_n < u$. At the time $t$ the leg is then at $X_n\left(t\right) = t - u_n > t - u = r^*$, and the step function in \eqref{eqn:clLegExact} is zero. In \figref{fig:clLegCone} such a leg is parallel to the edge $u' = u$. It cannot reach that edge and leaves through $v' = v$. A null leg on the branch $-1$ is on a ray $v' = v_n < v$ and is at $X_n\left(t\right) = v_n - t < r^*$, with the same conclusion.

For a null leg the correction \eqref{eqn:clLegExact} is zero at every field point, as we have just seen. For a leg with a mass there are field points at which it is not zero. We now find where they are, and how the soft theorem changes as a result. Consider a leg on the branch $-1$, which falls in, and a surface of constant $r^*$ inside the process. For this leg \eqref{eqn:clLegExact} is $- q_n Y_{\ell m}\left(\Omega_n\right)$ as long as $X_n\left(t\right) > r^*$, that is, until the leg itself has reached the surface, and zero afterwards. A null leg reaches the surface together with the ingoing front, at $v = v_0$. A leg with a mass is slower than the front and reaches the surface later, at $v = v_0 + \delta v_n$. The flux on the surface is therefore
\begin{equation}\label{eqn:clLegSteps}
    \mathcal{E}_{\ell m} ~ = ~
    \begin{cases}
    0 \, , & v < v_0 \, , \\[0.2em]
    - \tfrac{1}{2}\,\Delta\mathcal{Q}_{\ell m} - q_n Y_{\ell m}\left(\Omega_n\right) \, , & v_0 < v < v_0 + \delta v_n \, , \\[0.2em]
    - \tfrac{1}{2}\,\Delta\mathcal{Q}_{\ell m} \, , & v > v_0 + \delta v_n \, .
    \end{cases}
\end{equation}
After the leg has passed, the flux is the same as for a null leg. The mass splits the single step at $v_0$ into two, one at the front and one at the leg.

We now compute this delay. The coordinate $v' = t' + X_n$ is constant along a null ray that moves inward. Along the leg it increases at the rate $1 + \dot{X}_n$. By \eqref{eqn:scalarMass} the velocity of a leg that falls in is $\dot{X}_n = - \big(1 - m^2_{\ell_n}/E^2_n\big)^{1/2} \simeq - 1 + m^2_{\ell_n}/2E^2_n$, so that $1 + \dot{X}_n \simeq m^2_{\ell_n}\left(X_n\right)/2E^2_n$. The leg leaves the process at the radius $r^*_0$ with $v' = v_0$, and reaches the surface at the radius $r^*$. Integrating the rate over this part of the leg, with $\mathrm{d}t' \simeq - \mathrm{d}X_n$,
\begin{equation}\label{eqn:clLegDelay}
    \delta v_n ~ = ~ \int \mathrm{d}t' \, \big(1 + \dot{X}_n\big) ~ \simeq ~ \dfrac{1}{2E^2_n}\int_{r^*}^{r^*_0} \mathrm{d}r^{*\prime}\, m^2_{\ell_n}\left(r^{*\prime}\right) ~ = ~ \dfrac{R}{2E^2_n}\Big[ m^2_{\ell_n}\left(r^*_0\right) - m^2_{\ell_n}\left(r^*\right) \Big] \, .
\end{equation}
The last form uses $m^2_{\ell_n} \propto e^{r^*/R}$. On a surface far inside the process the second term is negligible and the delay is $R\,m^2_{\ell_n}\left(r^*_0\right)/2E^2_n$. It is finite because the mass vanishes exponentially towards the horizon.

\paragraph{The soft theorem.} In terms of step functions, \eqref{eqn:clLegSteps} is
\begin{equation}\label{eqn:clLegStepFunctions}
    \mathcal{E}_{\ell m} ~ = ~ - \, \dfrac{1}{2}\,\Delta\mathcal{Q}_{\ell m}\,\theta\left(v - v_0\right) - q_n Y_{\ell m}\left(\Omega_n\right)\Big[ \theta\left(v - v_0\right) - \theta\left(v - v_0 - \delta v_n\right) \Big] \, .
\end{equation}
The first term is the flux for a null leg. The second is the correction. It is $- q_n Y_{\ell m}\left(\Omega_n\right)$ on the interval between the front and the leg, and zero outside it. The soft theorem is the transform of the derivative of the flux, and the derivative of the second term has a delta function at each end of the interval, with opposite signs. Hence
\begin{align}\label{eqn:clLegMassCorrection}
    \int \mathrm{d}v \, e^{i\omega v}\,\partial_v\mathcal{E}_{\ell m} ~ &= ~ - \, \dfrac{1}{2}\,\Delta\mathcal{Q}_{\ell m}\,e^{i\omega v_0} - q_n Y_{\ell m}\left(\Omega_n\right) e^{i\omega v_0} + q_n Y_{\ell m}\left(\Omega_n\right) e^{i\omega\left(v_0 + \delta v_n\right)} \nonumber \\
    &= ~ - \, \dfrac{1}{2}\,\Delta\mathcal{Q}_{\ell m}\,e^{i\omega v_0} + q_n Y_{\ell m}\left(\Omega_n\right)\Big( e^{i\omega \delta v_n} - 1 \Big)\,e^{i\omega v_0} \, .
\end{align}
In the first line, the first term is \eqref{eqn:clSoftTheorem}, and the other two come from the two ends of the interval. For $\delta v_n = 0$ they cancel. In the second line they are combined into the correction due to the mass of the leg. For $\omega\,\delta v_n \ll 1$ we may expand the exponential, and the correction is $i\omega\,\delta v_n\,q_n Y_{\ell m}\left(\Omega_n\right) e^{i\omega v_0}$. To see how large it is, compare it with what the same leg contributes to the first term. The leg has $\sigma_n = -1$ and contributes $- q_n Y_{\ell m}\left(\Omega_n\right)$ to $\Delta\mathcal{Q}_{\ell m}$, and therefore $\tfrac{1}{2}\,q_n Y_{\ell m}\left(\Omega_n\right) e^{i\omega v_0}$ to the first term. The ratio of the two is $2i\omega\,\delta v_n$, which on a surface far inside the process is $i\omega R\,m^2_{\ell_n}\left(r^*_0\right)/E^2_n$ by \eqref{eqn:clLegDelay}. If several legs fall in, each contributes such a term with its own delay.

The first step of \eqref{eqn:clLegSteps} is not sharp. It is the front, which has the width $L$, and \eqref{eqn:clLegExact} holds only behind it. The two steps are therefore distinct only if the delay is large compared with $L$. If it is not, the leg passes the surface within the front, and its delay is not separable from the corrections of order $\omega L$ of \secref{sec:clProcessSize}.

For a leg on the branch $+1$, \eqref{eqn:clLegExact} is $q_n Y_{\ell m}\left(\Omega_n\right)\theta\left(r^* - X_n\left(t\right)\right)$. Such a leg moves outward and is at a larger radius than a field point inside the process, so the correction vanishes there until the leg has turned back and passed the field point, as in panel (b) of \figref{fig:clLegCone}. From then on it is $q_n Y_{\ell m}\left(\Omega_n\right)$. This is the step at $v_n$ in \eqref{eqn:clTimeline}, now without the approximation of the leg by its null asymptotes.

\subsection{Angular motion}\label{sec:clAngularMotion}

In \secref{sec:clCurrent} the angle $\Omega_n$ of a charge was held fixed. A leg of angular momentum $L_n$ has the angular velocity $f\left(r\right)L_n/r^2E_n$ by \eqref{eqn:clConserved}, which is small near the horizon but not zero. We now include it.

The equation \eqref{eqn:clCurl} contains only the components $J^{\ell m}_a$ of the current, so the transverse current of the moving charge does not enter it. The only change is in \eqref{eqn:clReducedComponents}, where the harmonic is now evaluated at a moving angle and $\kappa_n = - q_n Y_{\ell m}\left(\Omega_n\left(t\right)\right)$ depends on time. In \eqref{eqn:clSourceDef} the time derivative then acts on $\kappa_n$ as well, and adds
\begin{equation}\label{eqn:clAngularSource}
    \delta S_{\ell m} ~ = ~ - \, \dot{\kappa}_n\,\dot{X}_n\,\delta\left(r^* - X_n\right)
\end{equation}
to the source \eqref{eqn:clCurlPointCharge}.

As in \secref{sec:clLegMasses}, the field is $-1/2$ times the integral of the source over the part of the leg in the past light cone of the field point, between the times $t_i$ and $t_c$. The source \eqref{eqn:clAngularSource} contains no derivative of a delta function, so the ends of the radial integral do not contribute. For a null leg $\dot{X}_n = \sigma_n$, and the integral of $\dot{\kappa}_n$ over time is the change of $\kappa_n$. Hence
\begin{equation}\label{eqn:clAngular}
    \delta\mathcal{E}_{\ell m} ~ = ~ \dfrac{\sigma_n}{2}\,\Big[\kappa_n\Big]_{\text{leg}} ~ = ~ - \, \dfrac{\sigma_n q_n}{2}\,\Big[ Y_{\ell m}\left(\Omega_n\right)\Big]_{\text{leg}} \, ,
\end{equation}
where the bracket is $\kappa_n\left(t_c\right) - \kappa_n\left(t_i\right)$. The same result follows for a leg of any velocity from the line integral of \secref{sec:clLegMasses}, in which each crossing of a null edge contributes $\mp\kappa_n$ at the time of the crossing.

This has a simple meaning. An outgoing leg contributes $- \tfrac{1}{2}\,\sigma_n q_n Y_{\ell m}\left(\Omega_n\right)$ to \eqref{eqn:clPlateau}, with the harmonic at the angle at which the leg left the process. Adding \eqref{eqn:clAngular} replaces that angle by the angle of the leg at the time $t_c$, at which it leaves the past light cone of the field point. For an outgoing leg on the branch $\sigma_n = -1$, which leaves the process at $r^*_0$ and falls in, the angular velocity decays as $e^{r^*/R}$ along the leg. The angle therefore converges exponentially, and integrating the angular velocity along $X_n = r^*_0 - \left(t - t_0\right)$ gives the total change $f\left(r^*_0\right)L_n/RE_n$. Once the whole of this change lies in the past light cone, the harmonic in $\Delta\mathcal{Q}_{\ell m}$ is evaluated at the angle at which the leg reaches the horizon.

By \eqref{eqn:clBranchTransform} the radiated field on each branch is given by the transform of the source along the null coordinate of that branch. We compute the two transforms of \eqref{eqn:clAngularSource} for the same leg, for which $\dot{X}_n = -1$ and $\delta S_{\ell m} = \dot{\kappa}_n\,\delta\left(r^* - X_n\right)$. On its own branch $v = t + X_n$ is constant along the leg and equal to $v_0$, so the phase comes out of the integral. On the other branch $u = t - X_n = u_0 + 2\left(t - t_0\right)$ grows along the leg. To first order in the change of the angle, $\dot{\kappa}_n$ decays as $e^{-\left(t - t_0\right)/R}$ and the integral over time is elementary. The results are
\begin{equation}\label{eqn:clAngularTransforms}
    \int \mathrm{d}t \, \mathrm{d}r^* \, e^{i\omega v}\,\delta S_{\ell m} ~ = ~ \Big[\kappa_n\Big]_{\text{leg}}\,e^{i\omega v_0} \, , \qquad \int \mathrm{d}t \, \mathrm{d}r^* \, e^{i\omega u}\,\delta S_{\ell m} ~ = ~ \dfrac{\big[\kappa_n\big]_{\text{leg}}}{1 - 2i\omega R}\,e^{i\omega u_0} \, ,
\end{equation}
with the bracket now the change of $\kappa_n$ along the whole leg. On the branch the leg moves on, the harmonic is taken at the final angle at every frequency. On the other branch this happens for $\omega R \ll 1$. For $\omega R \gg 1$ the second transform is suppressed, and the angle is the one at the process.

For a leg that moves outward and turns back, the angle changes by an amount of order $RE_n/L_n$ during the turn, which is small when the turning point lies in the near-horizon region.

\subsection{The size of the process}\label{sec:clProcessSize}

In \secref{sec:clRetarded} the process was replaced by a point source, which is valid only at distances from the fronts large compared with $L$. Without that replacement, \eqref{eqn:clInOut} and the massless Green functions give the part of the radiated field that is sourced inside $D$. The part sourced by the legs outside $D$ was found in \secref{sec:clLegMasses}. The first is
\begin{equation}\label{eqn:clOutFieldExact}
    \mathcal{E}^{\text{out}}_{\ell m} - \mathcal{E}^{\text{in}}_{\ell m} ~ = ~ - \, \dfrac{1}{4}\int_D \mathrm{d}t' \, \mathrm{d}r^{*\prime}\,\Big[ \mathrm{sgn}\left(u - u'\right) + \mathrm{sgn}\left(v - v'\right) \Big]\,S_{\ell m}\left(x'\right) \, .
\end{equation}
Each step of \eqref{eqn:clOutField} is now spread over the width of $D$. The transform of each branch is \eqref{eqn:clBranchTransform}. Inside $D$ the null coordinate $w_\sigma$ differs from its value $w_{\sigma, 0}$ at $x_0$ by at most $L$, so for $\omega L \ll 1$ we may expand the exponential around $w_{\sigma, 0}$,
\begin{align}\label{eqn:clMoments}
    \int \mathrm{d}w_\sigma \, e^{i\omega w_\sigma}\,\partial_{w_\sigma}\mathcal{E}^{(\sigma)}_{\ell m} ~ &= ~ - \dfrac{1}{2}\int_D \mathrm{d}t \, \mathrm{d}r^* \, e^{i\omega w_\sigma}\,S_{\ell m} \nonumber \\
    &= ~ - \dfrac{1}{2}\,e^{i\omega w_{\sigma, 0}}\,\Big[ \Delta\mathcal{Q}_{\ell m} + i\omega\int_D \mathrm{d}t \, \mathrm{d}r^* \left(w_\sigma - w_{\sigma, 0}\right) S_{\ell m} + \ldots \Big] .
\end{align}
The first term is \eqref{eqn:clSoftTheorem}, by \eqref{eqn:clVertexSource}. The corrections are the higher moments of the source over $D$, and nothing else about the process enters. The first moment can be bounded without knowing the interaction. The source is a curl, and integrating by parts as in \eqref{eqn:clStokes} gives, for the outgoing branch,
\begin{equation}\label{eqn:clFirstMoment}
    \int_D \mathrm{d}t \, \mathrm{d}r^* \left(u - u_0\right) S_{\ell m} ~ = ~ \oint_{\partial D} \left(u - u_0\right) r^2 J^{\ell m}_a \, \mathrm{d}x^a + \int_D \mathrm{d}t \, \mathrm{d}r^* \, r^2\left(J^{\ell m}_t + J^{\ell m}_{r^*}\right) \, .
\end{equation}
In the first term each leg contributes $\mp\kappa_n$, as in \secref{sec:clProcess}, multiplied by the value of $u - u_0$ at which it crosses the boundary, which is at most $L$ in magnitude. By \eqref{eqn:clReducedComponents} the second term is, for each charge, $- \kappa_n$ times the change of $u$ along its worldline inside $D$, which is at most $2L$. The first moment is therefore of order $L$ times the charges. Its value depends on the paths of the charges inside $D$ and is not fixed by the legs. The ingoing branch is treated in the same way, and the $k$-th correction is of order $\left(\omega L\right)^k$. With $L$ of order $1/E_p$, this is the upper end $\omega \ll E_p$ of the window \eqref{eqn:clWindow}.

\subsection{Logarithms of the frequency}\label{sec:clNoLog}

In four-dimensional flat space the subleading classical soft factor carries $\ln\omega$ \cite{Sahoo:2018lxl, Saha:2019tub}. In the quantum theory the logarithm arises at one loop, and it has been related to an asymptotic symmetry \cite{Campiglia:2019wxe, Choi:2024ygx}. Classically, it has two origins. The long-range forces between the scatterers make their asymptotic trajectories drift logarithmically, and in gravity the radiation is in addition scattered by the long-range field. We consider the counterpart of each near the horizon. The soft theorem \eqref{eqn:clSoftTheorem} is a statement about the out-field, the free field that agrees with the field before the reflected wave returns. As in \cite{Feleppa:2026inb}, the limit $\omega \rightarrow 0$ refers to this free field. Within the window \eqref{eqn:clWindow} it is reached by first taking the process to the horizon, $\left|r^*_0\right| \rightarrow \infty$. In the opposite order there is no soft theorem, since below the window the flux cancels, as shown in \secref{sec:clReflectionSection}. The Green function of the full Schwarzschild potential is not analytic at $\omega = 0$, and this is the origin of the late-time tails \cite{Price:1971fb, Price:1972pw, Leaver:1986gd}. It concerns the reflected wave and the field after its return, which are not part of the out-field.

The effect of the background on the radiation is contained in the Green function, which is exact within the near-horizon potential. The Bessel functions $I_\nu$ and $K_\nu$ are entire functions of their order. The field \eqref{eqn:clExactFrequency} is therefore an entire function of $\omega$ at fixed radii, and has no logarithm at $\omega \rightarrow 0$. The direct term of \eqref{eqn:clGfreqNH}, which gives the soft theorem, does not depend on the potential at all. The reflected term does contain a logarithm, at frequencies large compared with $1/R$ and small compared with $\sqrt{\ell\left(\ell+1\right)}/R$. There Stirling's formula in \eqref{eqn:clReflectionExact} gives $\mathcal{R}\left(\omega\right) \simeq - i\exp\!\big[ 2i\omega R\left( 2\ln\left(2\omega R\right) - 2 - \ln\ell\left(\ell+1\right)\right)\big]$. A wave of high frequency is reflected where $\mu_\ell = \omega$, at a radius that grows as the logarithm of the frequency. This affects when the reflected pulse returns and not the soft theorem.

The legs do not drift either. In flat space the momentum of a charge approaches its final value as the inverse of the time, and the transform of such a tail is a logarithm of the frequency. Near the horizon the approach is exponential. By \eqref{eqn:clLegExact} the only effect of the motion of a leg on the field is the position of its step, and the transform of a step at a finite position is a phase. For a leg that falls in, the delay \eqref{eqn:clLegDelay} is a convergent integral, because $1 + \dot{X}_n$ vanishes as $e^{r^*/R}$ towards the horizon, that is as $e^{-t/R}$ along the leg. The correction of \secref{sec:clAngularMotion} has the same origin. There the transform of the exponential is the factor $1/\left(1 - 2i\omega R\right)$ of \eqref{eqn:clAngularTransforms}, which has a pole at $\omega = - i/2R$ and is analytic at $\omega = 0$.

\paragraph{Forces on the legs.} The forces between the charges, and the reaction of the radiation on them \cite{DeWitt:1960fc, Poisson:2011nh}, have not been included in the motion of the legs. By \eqref{eqn:clLegExact} a force can only move the step of a leg. We now show that it moves it by a finite amount, and that the leg still approaches a null ray exponentially. We use the Kruskal coordinates \eqref{eqn:clKruskal}, for which $\mathrm{d}U\,\mathrm{d}V = e^{\left(v - u\right)/2R}\,\mathrm{d}u\,\mathrm{d}v = f\left(r\right)\mathrm{d}u\,\mathrm{d}v$. Near the horizon the metric \eqref{eqn:metric} is then
\begin{equation}\label{eqn:clKruskalMetric}
    \mathrm{d}s^2 ~ = ~ - \, \mathrm{d}U\,\mathrm{d}V + R^2\,\mathrm{d}\Omega^2 \, ,
\end{equation}
and the future horizon is the surface $U = 0$. With $\mathrm{d}t\wedge\mathrm{d}r^* = \tfrac{1}{2}\,\mathrm{d}u\wedge\mathrm{d}v$ and $\mathcal{E}_{\ell m} = - r^2 F^{\ell m}_{t r^*}/f\left(r\right)$, the radial component of the field strength in these coordinates is
\begin{equation}\label{eqn:clKruskalField}
    F_{UV} ~ = ~ \dfrac{F_{t r^*}}{2 f\left(r\right)} ~ = ~ - \, \dfrac{\mathcal{E}}{2R^2} \, , \qquad \mathcal{E} ~ \coloneqq ~ \sum_{\ell m}\mathcal{E}_{\ell m}\,Y_{\ell m}\left(\Omega_n\right) \, .
\end{equation}
The radial electric flux is the field strength in coordinates that are regular on the horizon. Here $\mathcal{E}$ is the flux of the other charges at the position of the leg, and we assume only that it is bounded along the leg.

Consider a leg of mass $m$ and charge $q_n$ in radial motion, with momentum $p^\mu = m\,\mathrm{d}X^\mu/\mathrm{d}\tau$. By \eqref{eqn:clKruskalMetric} its Kruskal components obey $p^U p^V = m^2$. The metric of the $\left(U, V\right)$ plane is constant, so the equation of motion is $\mathrm{d}p^\mu/\mathrm{d}\tau = \left(q_n/m\right) {F^\mu}_\nu\,p^\nu$. With $g^{UV} = -2$ its $U$ component is $\mathrm{d}p^U/\mathrm{d}\tau = 2\left(q_n/m\right)F_{UV}\,p^U$. Along the worldline $\mathrm{d}/\mathrm{d}\tau = \left(p^U/m\right)\mathrm{d}/\mathrm{d}U$, and with \eqref{eqn:clKruskalField} this becomes
\begin{equation}\label{eqn:clKruskalForce}
    \dfrac{\mathrm{d}p^U}{\mathrm{d}U} ~ = ~ - \, \dfrac{q_n\,\mathcal{E}}{R^2} \, , \qquad \text{so that} \qquad p^U\left(U\right) ~ = ~ p^U_i - \dfrac{q_n}{R^2}\int_{U_i}^{U} \mathrm{d}U' \, \mathcal{E} \, ,
\end{equation}
where the subscript $i$ refers to the point at which the leg leaves $D$. The integral runs over a finite range of $U$ and $\mathcal{E}$ is bounded, so $p^U$ is finite on the horizon. For a leg that falls in it remains positive. The slope of the worldline is $\mathrm{d}V/\mathrm{d}U = p^V/p^U = m^2/\left(p^U\right)^2$, and the leg crosses the horizon at
\begin{equation}\label{eqn:clKruskalCrossing}
    V_h ~ = ~ V_i + m^2\int_{U_i}^{0} \dfrac{\mathrm{d}U}{\left(p^U\right)^2} \, ,
\end{equation}
which is finite. Since $v = 2R\ln\left(V/2R\right)$, the delay of the leg on the horizon is $\delta v_n = 2R\ln\left(V_h/V_i\right)$. Near the horizon $V \simeq V_h + m^2 U/\big(p^U_h\big)^2$, and with $U = - 2R\,e^{-u/2R}$,
\begin{equation}\label{eqn:clKruskalApproach}
    v ~ \simeq ~ v_h - \dfrac{4R^2 m^2}{\big(p^U_h\big)^2\,V_h}\;e^{-u/2R} \, .
\end{equation}
The leg approaches the ray $v = v_h$ exponentially, whatever the force.

Without a force $p^U$ is constant. The Killing energy is $E_n = \left(V p^U - U p^V\right)/4R$, and for $m^2_{\ell_n} \ll E^2_n$ it gives $p^U \simeq 4RE_n/V_i$. With $U_i V_i = - 4R^2 f\left(r^*_0\right)$, \eqref{eqn:clKruskalCrossing} then gives $V_h = V_i\big(1 + m^2 f\left(r^*_0\right)/4E^2_n\big)$ and $\delta v_n \simeq R\,m^2 f\left(r^*_0\right)/2E^2_n$, which is \eqref{eqn:clLegDelay} on the horizon. With the force, \eqref{eqn:clKruskalForce} changes $p^U$ by a relative amount of order $q_n\mathcal{E}\,f\left(r^*_0\right)/RE_n$, and the delay by the same relative amount. For a leg with angular momentum the first relation is $p^U p^V = m^2 + L^2_n/R^2$, and the rest is unchanged. The same steps apply to any force whose components in Kruskal coordinates are bounded on the horizon. 

A charge that escapes does not return to the near-horizon region, and its later motion affects the horizon only through the full potential. For the radiation that reaches infinity the logarithmic terms of flat space are present, as found for a probe scattered by a charged black hole \cite{Fernandes:2020tsq}. A leg that turns where the potential is not negligible radiates after the reflected front has returned, and is not part of the out-field. Within the near-horizon potential its radiation is in any case analytic at $\omega = 0$, since \eqref{eqn:clGfreq} is entire in $\omega$ and the leg approaches its null asymptotes exponentially, by \eqref{eqn:clTurningLeg}.

Other logarithms appear in the positions and not in the frequency. The tortoise coordinate, which is logarithmic in $r - R$, enters through the positions $u_0$ and $v_0$ in the phases, and $\ln\ell\left(\ell+1\right)$ enters through the reflection coefficient \eqref{eqn:clReflection}.

\section{Memory}\label{sec:clGaussLaw}

Electromagnetic memory at null infinity was introduced in \cite{Bieri:2013hqa, Susskind:2015hpa, Pasterski:2015zua}, and notions of memory on a horizon in \cite{Donnay:2018ckb, Rahman:2019bmk, Adami:2021nnf}. In \cite{Feleppa:2026inb} the memory is the change of the Moncrief variable on a surface of constant $r^*$, and the Ward identity of the soft charge is the statement that it is conserved in a scattering process. In this section we collect what the classical solution says about it. We first split the memory into a part carried by the radiation and a part carried by the charges. We then evaluate it for the retarded field and for the radiated field, and show that the two parts cancel in the difference between the out- and in-fields.

On a surface of constant $r^*$ we write $\Delta$ for the value of a quantity at late times minus its value at early times. The memory is
\begin{equation}\label{eqn:clMemoryDef}
    N_{\ell m} ~ \coloneqq ~ \Delta\Psi_{\ell m} \, .
\end{equation}
By \eqref{eqn:clPsiFromEG}, $\ell\left(\ell+1\right)\Psi_{\ell m} = \mathcal{E}_{\ell m} - G_{\ell m}$. Taking the difference $\Delta$ of both sides, and writing $\mathcal{Q}_{\ell m} = - \Delta G_{\ell m}$ as in \secref{sec:clCurrent},
\begin{equation}\label{eqn:GaussLawMemory}
    \ell\left(\ell+1\right)N_{\ell m} ~ = ~ \Delta\mathcal{E}_{\ell m} + \mathcal{Q}_{\ell m} \, , \qquad N^{\text{rad}}_{\ell m} ~ \coloneqq ~ \dfrac{\Delta\mathcal{E}_{\ell m}}{\ell\left(\ell+1\right)} \, , \qquad N^{\mathrm{C}}_{\ell m} ~ \coloneqq ~ \dfrac{\mathcal{Q}_{\ell m}}{\ell\left(\ell+1\right)} \, .
\end{equation}
The memory is the sum of two parts, $N_{\ell m} = N^{\text{rad}}_{\ell m} + N^{\mathrm{C}}_{\ell m}$. The first is the change in the radial electric flux. The second is the Coulomb memory of the charges that crossed the surface. By \eqref{eqn:clDeltaGCrossing} each of them contributes $\sigma_n q_n Y_{\ell m}\left(\Omega_n\right)$ to $\mathcal{Q}_{\ell m}$.

The simplest example is the free leg of \secref{sec:clFreeLeg}. Its radial electric flux vanishes, so $N^{\text{rad}}_{\ell m} = 0$, and its memory \eqref{eqn:clFreeLegMemory} is its Coulomb memory. For a scattering process two statements must be distinguished.

\paragraph{The memory of the retarded field.} The first concerns the retarded field, on a surface of constant $r^*$ inside the process. Before the ingoing front arrives the flux vanishes. Between the arrival of the ingoing front at $v_0$ and that of the reflected front at $v_1$ it has the value \eqref{eqn:clPlateau}. If the late end of the surface lies in this interval,
\begin{equation}\label{eqn:clDeltaE}
    \Delta\mathcal{E}_{\ell m} ~ = ~ - \, \dfrac{1}{2}\,\Big( \mathcal{Q}^{\text{out}}_{\ell m} - \mathcal{Q}^{\text{in}}_{\ell m} \Big) \qquad \text{for} \qquad v_0 ~ < ~ v ~ < ~ v_1 \, ,
\end{equation}
with the additional steps of \eqref{eqn:clTimeline} if legs turn back. Once the reflected front has passed, the flux is back at zero by \eqref{eqn:clFieldWithReturn} and $\Delta\mathcal{E}_{\ell m} = 0$. The radiative part of the memory is then gone, and the memory on the surface is the Coulomb memory of the charges that have crossed it.

\paragraph{The radiated memory.} The second statement concerns the out-field relative to the in-field, which is what the oscillators of the amplitude measure. Here the out- and in-fields are the free massless fields of \secref{sec:clOutFieldSection}, each continued to all times. We write $N^{\text{rad, out}}_{\ell m}$ and $N^{\text{rad, in}}_{\ell m}$ for their contributions to \eqref{eqn:GaussLawMemory}.

On a surface of constant $r^*$ both $u$ and $v$ run from $-\infty$ to $+\infty$ as $t$ does. Each of the two sign functions in \eqref{eqn:clOutField} therefore changes from $-1$ to $+1$, and the bracket changes by four. With the prefactor $- \tfrac{1}{4}\,\Delta\mathcal{Q}_{\ell m}$,
\begin{equation}\label{eqn:clRadiatedMemory}
    N^{\text{rad, out}}_{\ell m} - N^{\text{rad, in}}_{\ell m} ~ = ~ - \, \dfrac{\mathcal{Q}^{\text{out}}_{\ell m} - \mathcal{Q}^{\text{in}}_{\ell m}}{\ell\left(\ell+1\right)} \, .
\end{equation}
This is the radiated memory of \cite{Feleppa:2026inb}. It is the sum of the two steps \eqref{eqn:clBranchSteps}, one from each branch. The retarded field \eqref{eqn:clDeltaE} carries half of it. The reason is that the retarded field has only the future light cone of the process, and changes from zero to $-\Delta\mathcal{Q}_{\ell m}/2$. The difference of the out- and in-fields has both light cones, and changes from $+\Delta\mathcal{Q}_{\ell m}/2$ to $-\Delta\mathcal{Q}_{\ell m}/2$.

\paragraph{Conservation of the memory.} By \eqref{eqn:clRadiatedMemory} the radiative part of the memory differs between the out-field and the in-field by $- \Delta\mathcal{Q}_{\ell m}/\ell\left(\ell+1\right)$. We now show that the Coulomb part differs by $+ \Delta\mathcal{Q}_{\ell m}/\ell\left(\ell+1\right)$, so that the memory itself is the same for both. For this we need the Gauss functions that go with the out- and in-fields. Let $G^{\text{out}}_{\ell m}$ be \eqref{eqn:clGaussFunction} for the outgoing legs, continued to all times as free legs through $x_0$, and $G^{\text{in}}_{\ell m}$ the same for the incoming legs.

A leg through $x_0$ on the branch $\sigma_n = +1$ has $X_n\left(t\right) - r^* = u - u_0$, and a leg on the branch $\sigma_n = -1$ has $X_n\left(t\right) - r^* = v_0 - v$. Writing $\kappa^{\text{out}}_{\pm}$ for the sum of $\kappa_n$ over the outgoing legs on the branch $\pm 1$, and $\kappa^{\text{in}}_{\pm}$ for the incoming ones,
\begin{equation}\label{eqn:clGaussOutIn}
    G^{\text{out}}_{\ell m} - G^{\text{in}}_{\ell m} ~ = ~ \left(\kappa^{\text{out}}_{+} - \kappa^{\text{in}}_{+}\right)\theta\left(u - u_0\right) + \left(\kappa^{\text{out}}_{-} - \kappa^{\text{in}}_{-}\right)\theta\left(v_0 - v\right) \, .
\end{equation}
Suppose the charge is conserved at the angle of the process, so that $\kappa^{\text{out}}_{+} + \kappa^{\text{out}}_{-} = \kappa^{\text{in}}_{+} + \kappa^{\text{in}}_{-}$. The two coefficients in \eqref{eqn:clGaussOutIn} are then opposite. By \eqref{eqn:clKappa} and the definition of $\Delta\mathcal{Q}_{\ell m}$ in \eqref{eqn:clVertexSource}, the first of them is $- \Delta\mathcal{Q}_{\ell m}/2$. With $\theta\left(y\right) = \tfrac{1}{2}\left(1 + \mathrm{sgn}\,y\right)$ the constant parts cancel, and
\begin{equation}\label{eqn:clGaussStep}
    G^{\text{out}}_{\ell m} - G^{\text{in}}_{\ell m} ~ = ~ - \, \dfrac{1}{4}\,\Delta\mathcal{Q}_{\ell m}\,\Big[ \mathrm{sgn}\left(u - u_0\right) + \mathrm{sgn}\left(v - v_0\right) \Big] \, .
\end{equation}
This is the right-hand side of \eqref{eqn:clOutField}. The Gauss function and the radial electric flux change by the same amount, and by \eqref{eqn:clPsiFromEG} the Moncrief variable does not change,
\begin{equation}\label{eqn:clPsiConserved}
    \Psi^{\text{out}}_{\ell m} - \Psi^{\text{in}}_{\ell m} ~ = ~ \text{const.} \qquad \text{and} \qquad N^{\text{out}}_{\ell m} ~ = ~ N^{\text{in}}_{\ell m} \, .
\end{equation}
The zero mode of the radiation cancels the change in the Coulomb memory.

In \cite{Feleppa:2026inb} this is the Ward identity of the soft charge, which is $- \ell\left(\ell+1\right)\lambda_{\ell m}\Delta\Psi_{\ell m}$ for the gauge parameter $\lambda_{\ell m}$. As at null infinity, the identity is established by the soft theorem. Here the soft theorem, and with it the identity, follows from the field equations for legs on either branch. Relations of the form of a soft photon theorem near static spherical horizons have also been proposed starting from a Ward identity \cite{Cheng:2022xyr, Zhuge:2026oap, Zhang:2026nea}. There a charge on the future horizon is equated with a charge on the past horizon, with a matching of the two at the bifurcation sphere, and the scattering is assumed to conserve it. The identity \eqref{eqn:clPsiConserved} is not of this form. It is the Ward identity of the soft charge on a surface of constant $r^*$, which the legs cross in both directions, and it follows from the field equations.

\section{Conclusions}\label{sec:clConclusions}

We have derived the soft photon theorem near the horizon of a Schwarzschild black hole from the classical Maxwell equations. The radiation of a scattering process is governed by the single equation \eqref{eqn:clCurl} for the radial electric flux. Its total source is the change $\Delta\mathcal{Q}_{\ell m}$ in the flux-weighted charge of the legs, and the field it radiates is a step of height $-\Delta\mathcal{Q}_{\ell m}/2$ on each of the two radial branches. This is the soft theorem \eqref{eqn:clSoftTheorem}. It agrees with the amplitude of \cite{Feleppa:2026inb}, including the sign, and it was obtained without a mass shell for the photon and without any assumption on the process beyond its being confined to a finite region.

The derivation used three properties of the near-horizon region. Every charged leg becomes radial and null there, so that the source of the radial electric flux is confined to the process. Its integral over the process is a boundary integral, which is fixed by the legs. The wave operator of each partial wave is conformal to that of a field of constant mass in the Kruskal coordinates, which gives the Green function in closed form. As long as the causal diamond between the source and the field point stays where the potential is negligible, that Green function is constant inside the light cone. This is why the two branches receive equal steps, and why a leg that turns back smoothly radiates as one that reverses at a point.

The soft theorem itself used only the massless form of the Green function. This is not special to the horizon. The potential of a partial wave vanishes at both ends of the tortoise coordinate, at the horizon and at null infinity, and at both the partial waves become free massless fields in two dimensions. What is special to the horizon is that the process takes place inside this region, so that both radial branches are radiative. At this order the geometry enters only through the surface gravity and the radius of the sphere, and we expect the same result for any non-extremal Killing horizon with a compact cross-section. The electromagnetic memory of a Killing horizon was studied in \cite{Danielson:2022tdw, Danielson:2022sga}.

A second difference from null infinity is that, in the near-horizon potential, the radiation does not escape. The outgoing step is reflected by the potential with a change of sign, and a leg that cannot escape turns back, so that both return to a surface near the horizon. For a process at a given position the soft theorem with its two branches therefore holds in the window of frequencies \eqref{eqn:clWindow}. The limit of vanishing frequency refers to the out-field, and is reached by first taking the process to the horizon, as in \cite{Feleppa:2026inb}. Once everything has returned, the radial electric flux is back at its initial value, and the memory on the surface is the Coulomb memory of the charges that crossed it. Inside the window the corrections are set by the size of the process and by the delays of the legs. They contain no logarithm of the frequency, because a charge that falls in approaches the horizon exponentially in Killing time.

Several restrictions remain. The charges are test charges on a fixed background, and the backreaction on the geometry has not been included. The legs were taken to move on geodesics. In \secref{sec:clNoLog} we showed that a force that is bounded in Kruskal coordinates shifts the step of a leg by a finite amount. This covers the Lorentz force of the other charges. For the reaction of the radiation we have assumed that it is bounded there and have not shown it. The field of a leg that turns where the potential of the photon is not negligible was not computed. The odd-parity sector was not considered, and the analysis is classical throughout. The potential was taken to be exponential. This is accurate deep in the near-horizon region. A wave of low frequency, however, is reflected where $f\left(r\right)$ is of order $1/\ell\left(\ell+1\right)$, and for small $\ell$ this leaves the constant in the return time \eqref{eqn:clReturnTime} uncertain at order $R/\ell\left(\ell+1\right)$. A leg or a wave with enough energy to cross the barrier leaves the near-horizon region altogether, and following it requires the Green function of the full Schwarzschild potential.

Two questions follow from this. The first is whether the return of the radiation, and with it the statement that the late-time memory is the Coulomb memory alone, survives in the full potential, where part of the radiation reaches infinity \cite{O:2023qjv}. In the full potential the form \eqref{eqn:clGfreqNH} of the Green function still holds at radii where the potential is negligible, with $\mathcal{R}\left(\omega\right)$ the reflection coefficient of the Schwarzschild barrier. The reflection is then no longer total, and the part of the outgoing step that is not reflected reaches infinity. For a scalar field the modes near the horizon were joined to those at infinity through the reflection and transmission coefficients of the barrier in \cite{Betzios:2020xuj}. The second is the corresponding derivation for gravitational radiation, for which the classical soft theorem in flat space is known to subleading order \cite{Saha:2019tub}. We leave both for future work.

\section*{Acknowledgements}

I am supported by the Delta-Institute for Theoretical Physics (D-ITP) that is funded by the Dutch Ministry of Education, Culture and Science (OCW).

\printbibliography

\end{document}